\documentclass[lettersize,journal]{IEEEtran}

\usepackage{amsmath,amssymb,amsfonts}
\usepackage{xcolor,soul,framed}
\usepackage{amsbsy,marvosym,caption,threeparttable,subfigure,float,lastpage,lscape,listings, bm}
\usepackage{eurosym,mathrsfs,fancyhdr,indentfirst,color,upgreek,warpcol}
\usepackage{graphicx, tabularx, booktabs, multirow, multicol}
\usepackage{url}
\usepackage{epsfig, epstopdf}
\usepackage{verbatim}
\let\labelindent\relax
\usepackage{enumitem}				
\usepackage{amsthm}                 
\theoremstyle{definition}
\newtheorem{owndefinition}{Definition}		
\usepackage{algorithmic}
\usepackage[linesnumbered,ruled,vlined]{algorithm2e}				
\usepackage[numbers, sort&compress]{natbib}
\SetKwComment{Comment}{$\rhd$ }{}
\usepackage{hyperref}
\hypersetup{
	colorlinks=true,
	linkcolor=blue,
    anchorcolor=blue,
    citecolor=blue}

\usepackage{tikz,xcolor}
\definecolor{lime}{HTML}{A6CE39}
\DeclareRobustCommand{\orcidicon}{%
    \begin{tikzpicture}
    \draw[lime, fill=lime] (0,0) 
    circle [radius=0.16] 
    node[white] {{\fontfamily{qag}\selectfont \tiny ID}};	\draw[white, fill=white] (-0.0625,0.095) 
    circle [radius=0.007];	\end{tikzpicture}
    \hspace{-2mm}}
\foreach \x in {A, ..., Z}{%
    \expandafter\xdef\csname orcid\x\endcsname{\noexpand\href{https://orcid.org/\csname orcidauthor\x\endcsname}{\noexpand\orcidicon}}
    }

\begin{document}

\title{PigMap2: A Physical Information Guided Technology Mapping Framework}

\author{
Cunqing~Lan$^*$\orcidD{},
Hongyang~Pan$^*$\orcidA{},
Zhiang~Wang\orcidC{},~\IEEEmembership{Member,~IEEE},
Xuan~Zeng\orcidE{},~\IEEEmembership{Senior Member,~IEEE},
Fan~Yang\orcidF{},~\IEEEmembership{Member,~IEEE}, and
Keren~Zhu\orcidG{},~\IEEEmembership{Member,~IEEE}

\thanks{
This research is supported partly by the National Natural Science Foundation of China (NSFC) Research Projects under Grant 92473207, Grant 62504054, Grant 92373207 and Grant 62474050, 
 partly by Science and Technology Commission of Shanghai Municipality Project (24JD1400800),
 and partly by the State Key Laboratory of Integrated Chips and Systems, Fudan University (No. SKLICS-Z202404).
$^*$Both authors contributed equally to this work. \emph{(Corresponding authors: Zhiang Wang and Keren Zhu.)}

Cunqing Lan, Hongyang Pan, Zhiang Wang, Xuan Zeng, Fan Yang, and Keren Zhu are with the College of Integrated Circuits and Nano-Micro Electronics, State Key Laboratory of Integrated Chips and Systems, Fudan University, Shanghai 200433, China (Emails: \{zhiangwang, krzhu\}@fudan.edu.cn).

This work has been published in \emph{IEEE Transactions on Computer-Aided Design of Integrated Circuits and Systems} (DOI: 10.1109/TCAD.2025.3618931). \copyright~2026 IEEE. Personal use of this material is permitted. Permission from IEEE must be obtained for all other uses, in any current or future media, including reprinting/republishing this material for advertising or promotional purposes, creating new collective works, for resale or redistribution to servers or lists, or reuse of any copyrighted component of this work in other works.

\emph{Author's Note (arXiv Corrected Version):} This preprint corrects calculation and subset-alignment errors in the summary rows (Geo., Impro., and Over.) of Tables~II and~III, along with minor corresponding numerical and typographical errors in the text, relative to the published version. All individual per-benchmark measurements and primary conclusions against the baseline remain unchanged.
}}
\markboth{PREPRINT}
{Lan\MakeLowercase{\textit{et al.}}: PigMap2: A Physical Information Guided Technology Mapping Framework}

\maketitle

\begin{abstract}
    A typical VLSI design flow is divided into separate front-end logic synthesis and back-end physical design stages. 
    This separation often necessitates time-consuming iterations between these stages to achieve closure on performance, power, and area metrics which rely on physically aware synthesis methodologies.  
    Existing approaches face significant challenges in two key areas: first, utilizing feedback from physical metrics to refine synthesis operations, and second, establishing comprehensive metrics that bridge the gap between logic synthesis and physical design.  
    To address these limitations, this paper introduces \texttt{PigMap2}, a novel technology mapping framework designed to integrate physical information into logic synthesis through intermediate representation~(IR) placement.
    \texttt{PigMap2} leverages placement-derived wirelength and congestion metrics to guide technology mapping, generating physical-design-friendly netlists. 
    Key contributions include a fast IR placement algorithm, physically aware metrics, and a novel mapping algorithm.
    We evaluate our framework using the EPFL benchmark suite and IWLS'05 benchmark suite with ASAP7 technology, employing the OpenROAD tool for place-and-route.
    Compared with OpenROAD flow scripts, \texttt{PigMap2} achieves a 12.7\% overall PPA improvement over the current mapping flow and achieves 3.3\% further improvement over the previous best mapping scheme of \texttt{PigMap} on the EPFL benchmarks. \texttt{PigMap2} also achieves a 22.6\% improvement in WNS and a 34.4\% reduction in power consumption while maintaining consistent area, compared with the default mapping flow of Yosys on the IWLS'05 benchmark suite.
\end{abstract}


\section{Introduction}
\label{sec:intro}
The inherent complexity of very large scale integration~(VLSI) design has traditionally necessitated the separation of electronic design automation~(EDA) flows into discrete stages. 
However, relentless advancements in semiconductor technology, characterized by increased transistor densities and reduced gate sizes, have amplified the impact of circuit interconnects. 
This heightened influence of interconnects diminishes the effectiveness of the traditional discrete-stage approach, particularly because conventional synthesis flows often model circuits as abstract logic networks, neglecting the significant impact of interconnects. 
Consequently, opportunities to optimize for timing, routability, and power consumption are missed early in the design process. 
This oversight compels designers to engage in lengthy and inefficient iterations of the synthesis-place-route loop to meet desired performance targets.
To address this critical limitation, the EDA industry has embraced a ``shift-left'' strategy, aiming to accelerate the design cycle and enhance performance by proactively considering potential later-stage issues (such as place-and-route challenges) during earlier design stages~\cite{21IJCA_Bhardwaj_Shiftleft}.

Among the ``shift-left'' methodologies, physically aware synthesis is a prominent approach that improves the quality of a synthesized netlist by incorporating physical information early in the design flow. 
These methods, however, must navigate an inherent trade-off between the scope of optimization and the accuracy of the available physical information.
This trade-off is evident in the conventional approaches. 
On one end of the spectrum, post-placement resynthesis performs local optimizations like sizing and buffer insertion after an initial placement is complete~\cite{07PI_Alpert_physyntec,24DAC_Pu_Lesyn,20WOSET_Agiza_openphysyn}.
While this technique benefits from highly accurate physical data, its optimization potential is limited as it cannot alter the global structure of the netlist. 
On the other end, simultaneous mapping and placement treats technology mapping and physical placement as a single, unified optimization problem~\cite{94ICCAD_Togawa_maple,98TCAD_togawa_maple,08ICCAD_liu_delay,97ICCAD_lou_exact,98DAC_salek_dsm}. 
Although this offers a vast optimization space, the NP-hard nature of the problem renders it computationally infeasible for modern, large-scale designs.
To bridge this gap, modern techniques often focus on guiding the synthesis process before placement. 
For instance, methods based on graph neural networks~(GNNs) predict physical metrics like net length, timing, and congestion from the pre-synthesis netlist~\cite{19VLSISOC_kirby_congestionnet, 22TCAD_xie_preplacenetlength,23ICCAD_agiza_graphsym}.
This predicted information is then used to guide technology mapping toward a more physical-design~(PD)-friendly netlist.
While this strategy provides a broader, global view for optimization, its effectiveness is constrained by the accuracy of the predictions.

Building on these concepts, our prior work, \texttt{PigMap}~\cite{24ICCAD_Pan_Physically}, introduces a technology mapping approach guided by the placement of primitive logic gates. 
Instead of relying on prediction, \texttt{PigMap} first places the nodes of an and-inverter graph~(AIG) to extract concrete location. 
This early physical insight enables a globally-aware technology mapping process, combining physical awareness with high optimization potential.
Despite its advancements, we observe that \texttt{PigMap} suffers from excessive runtime in back-end flow~(shown in Figure~\ref{fig:rt}), particularly during the routing stage.
This slowdown indicates that a mapping solution optimized for a global objective can be undermined by unaddressed local issues in the final implementation. 
These problems not only inflate the runtime of back-end tools but also degrade the final power, performance, and area~(PPA).
While other synthesis techniques have focused on mitigating congestion~\cite{06DAC_Mishchenko_DAG,03TCAD_Pandini_Global,04ICCAD_Chatterjee_A,07_Saxena_Congestion} and enhancing routability~\cite{94TCAD_Schlag_Routability,05ISPD_Shelar_An,06TCAD_Shelar_Technology}, they often do so at the expense of overall PPA.
This reveals a critical need for a framework that can resolve localized routability challenges without compromising the global quality of the solution.

To bridge this critical gap between global optimization and local implementation challenges, we introduce \texttt{PigMap2}, a novel technology mapping framework that extends beyond placement-awareness to address routability. 
Unlike other conventional methods, \texttt{PigMap2} integrates routability awareness into the mapping process, allowing it to resolve potential routing hotspots. 
This is achieved through a comprehensive physical metric that balances both wirelength and routability, enabling the framework to mitigate power and timing issues while simultaneously preventing the congestion that degrades performance. 
Furthermore, \texttt{PigMap2} advances beyond the limitations of typical mappers by extending its physical guidance to sequential circuits. 
By treating D flip-flops~(DFFs) as movable elements during its sequential circuit intermediate representation~(IR) placement, the framework models their physical distribution, enabling optimization for complex, real-world designs.
Our contributions are summarized as follows:
\begin{itemize}[leftmargin=*, topsep=4pt]
    \item We propose \texttt{PigMap2}, a novel combinational technology mapping framework that generates high-quality, PD-friendly netlists by using complex physical constraints derived from an initial placement of the sequential circuit's IR.
    \item We introduce a fast, GNN-based IR placement algorithm that treats sequential elements as movable nodes. This approach captures the topological and physical relationships across the entire circuit, enabling the generation of accurate physical constraints for the subsequent mapping process.
    Leveraging this IR placement, we develop a comprehensive physical metric that considers both wirelength and routability. This metric simultaneously addresses timing and power consumption while mitigating local routing congestion, thereby improving overall PPA and back-end tool performance.
    We extend the framework to manage sequential circuits by integrating the physically aware combinational mapping with DFF mapping. This ensures \texttt{PigMap2} can generate PD-friendly netlists for complex, real-world designs.
    \item The proposed mapping algorithm is implemented in the open-source logic synthesis tool phyLS~\footnote{~\url{https://github.com/panhomyoung/phyLS}}. Experiments on the EPFL and IWLS'05 benchmark suites demonstrate the superiority of \texttt{PigMap2} over state-of-the-art~(SOTA) mappers. Specifically, \texttt{PigMap2} achieves a 12.7\% overall PPA improvement on the EPFL benchmarks and a 22.6\% improvement in WNS and 34.4\% reduction in power consumption on the IWLS'05 benchmarks compared to leading open-source flows.
\end{itemize}

The remainder of this article is organized as follows.
Section~\ref{sec:rw} provides a literature review of physically aware synthesis.
Section~\ref{sec:pre} introduces the terminology and background.  
Section~\ref{sec:over} describes the outline of our approach. 
Section~\ref{sec:ap} covers the implementation of IR placement, Section~\ref{sec:pi} describes the generation of physical information, and Section~\ref{sec:PigMAP} presents the physically aware mapping algorithm. 
Section~\ref{sec:exp} shows experimental results, and 
Section~\ref{sec:con} concludes this article and outlines future research directions.
\section{Related Work and Motivation}
\label{sec:rw}
Physically aware synthesis enhances performance by incorporating actual design data and physical library information into the synthesis process. 
Researchers have long used placement features, such as load distribution~\cite{07TCAD_karandikar_technology}, congestion~\cite{01ICCAD_Kutzschebauch_Congestion,02DATE_Pandini_Congestion,02ISPD_Pandini_Understanding}, and post-route information~\cite{12DAC_Li_guidingPDclosure,23ICCD_zhu_delay}, as constraints to guide mapping algorithms. 
This has led to various approaches, including logic optimization methods that leverage placement information~\cite{18ALS_Reis_Physical,01ICCAD_gosti_addressing} and techniques that perform simultaneous mapping and placement to preserve the complete physical context in the final netlist~\cite{06DAC_Lin_Optimal,11TCAD_Liu_Simultaneous,13ICCAD_Ebrahimi_Aging}. 
The field evolved from early efforts in the 1990s, which focused on logic resynthesis with post-placement delay models for FPGA mapping~\cite{93ASICON_gao_placement,98TCAD_togawa_maple,95TCAD_chen_combining,97ICCAD_lou_exact,98ICCD_lu_combining,98FPGA_pan_new}, to more advanced methods in the 2000s and 2010s that enabled a seamless integration of logic synthesis and placement. 
This integration allows for more accurate prediction of path delays during mapping~\cite{08ICCD_Huang_A,12DAC_Li_guidingPDclosure} and better management of interconnect effects during resynthesis~\cite{09ISPD_Liu_A}.

\begin{figure}[t]
  \centering  
  \subfigure[Conventional physically aware synthesis methodology]{
    \label{fig:flowps2}
    \includegraphics[width=0.47\linewidth]{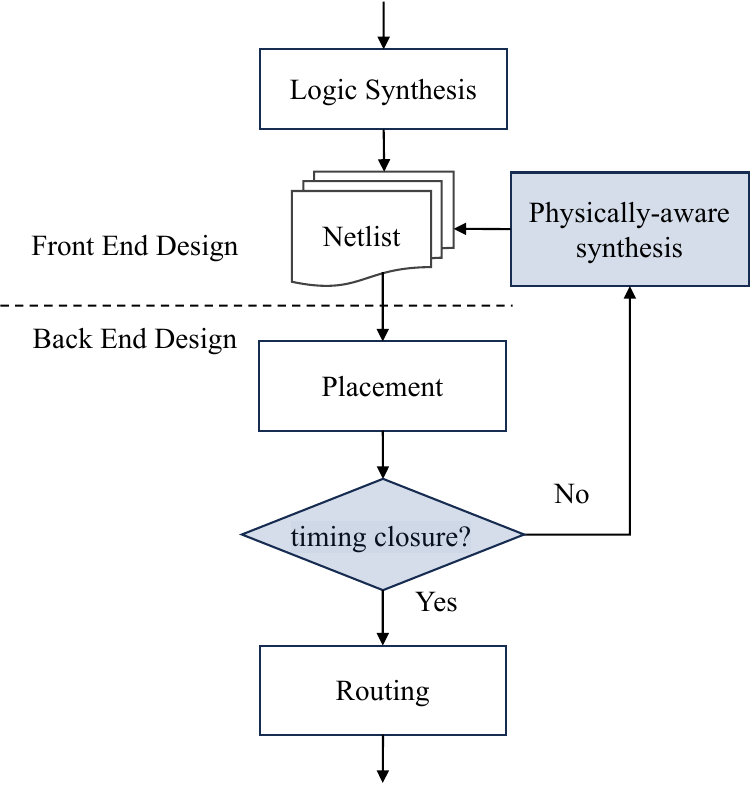}}
  \subfigure[Our proposed flow with placement-guided technology mapping]{
    \label{fig:flowps1}
    \includegraphics[width=0.47\linewidth]{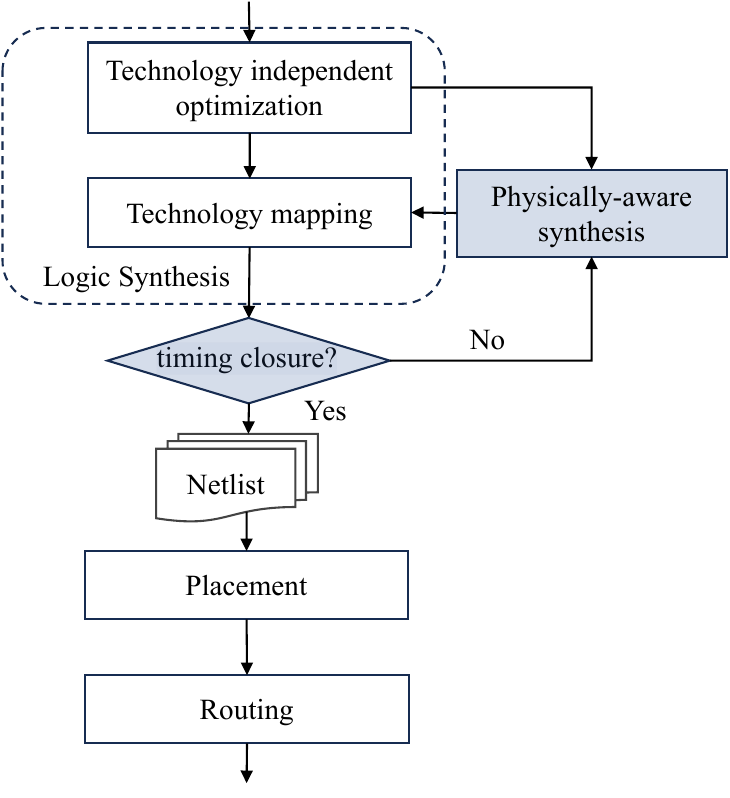}}
  \caption{Different physically aware synthesis flows.}
  \label{fig:flowps}
  \vspace{-3mm}
\end{figure}

\begin{figure*}[t]
  \centering
  \includegraphics[width=0.7\linewidth]{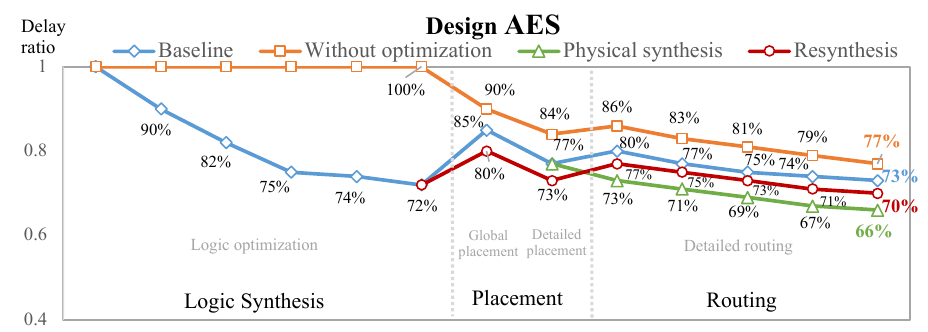}
  \caption{The end-to-end experiment for the AES design was conducted using the OpenROAD full flow and ASAP7 technology, with delay trends recorded throughout the process. The Y-axis represents the critical path delay ratio, while the X-axis shows the iteration steps, which include five rounds of logic optimization, two rounds of placement iterations (global placement and detailed placement), and five rounds of detailed routing optimization.}
  \label{fig:gap}
  \vspace{-3mm}
\end{figure*}

To incorporate these techniques into the conventional synthesis workflow, additional steps are introduced, as shown in Figure~\ref{fig:flowps2}. The process begins with logic synthesis, followed by multiple iterations of physically aware synthesis using the post-placement netlist until timing closure is achieved.
In contrast, our approach, illustrated in Figure~\ref{fig:flowps1}, pushes this concept further toward the front-end of the design flow. It begins with technology-independent optimization, followed by the integration of physical awareness into the technology mapping stage. The mapping process is iteratively refined until a satisfactory result is achieved.
This methodology establishes a foundational flow for our physically aware synthesis and serves as a basis for constructing a variety of physical design flows to achieve an optimal mapping solution.

Furthermore, Figure~\ref{fig:gap} illustrates the performance gaps between different front-end implementation strategies by showing the delay trends observed in an AES circuit during experiments using the end-to-end OpenROAD flow~\cite{24_openroad_script} with the academic \emph{Arizona State Predictive PDK 7nm}~(ASAP7) technology~\cite{16MJ_Clark_asap7}. 
The blue curve represents the standard flow, starting with logic optimizations, while the orange curve indicates the flow without any logic optimizations.
The red and green curves correspond to the gate-level resynthesis and physically aware synthesis, respectively.
Multiple rounds of technology-independent optimization reduce the delay of the pre-mapping netlist by 28\% in the front-end stage. 
However, since the mapper changes the logic representation, delay estimates shift. 
By the post-route stage, omitting these optimizations (orange curve) results in only a slight increase in normalized delay, from 73\% to 77\% of the baseline.
Gate-level resynthesis achieves a 3\% final delay reduction compared to the default flow, while physically aware synthesis yields a 7\% improvement, benefiting from accurate placement-derived information.
Physical synthesis, which incorporates full placement data, provides the most significant improvements, highlighting the critical role of physical context in the synthesis process.
These observations demonstrate the importance of incorporating back-end information during mapping and reveal a weak correlation between critical paths before mapping and those after implementation.
These insights point to a key solution: developing an efficient physically aware synthesis flow that employs a robust mapping algorithm leveraging placement-derived physical information.

\section{Preliminaries}
\label{sec:pre}
In this section, we review the background of Boolean networks, technology mapping, and the place-and-route processes. 
Table~\ref{tab:para} summarizes important terms and their respective meanings.
\begin{table}[h]
    \centering
    \fontsize{8}{10}\selectfont
    \caption{Notation and Parameters.}  
    \label{tab:para}
    \begin{tabularx}{\hsize}{@{}@{\extracolsep{\fill}}|l|X|@{}}  
    \hline 
    \multicolumn{1}{|c|}{\textbf{Notation}}   & \multicolumn{1}{c|}{\textbf{Description}} \\
    \hline 
    $G = (V, E)$                     & Graph $G$ with nodes $V$ and edges $E$  \\ \hline
    $C_v, \mathbf{G}_v$              & The cuts and the matched supergates of node $v$  \\ \hline
    $c_v, G_v$                       & The best cut and the best supergate of node $v$  \\ \hline
    $D,AF(v)$                        & Delay and area estimate of node $v$ \\ \hline
    $MW,TW$, \emph{RUDY}             & Maximum HPWL, total HPWL, and RUDY   \\ \hline
    $w^k,h^k$                        & The width and height of bounding box for net $k$   \\ \hline
    $\mathbf{A}$                     & Logic network AIG   \\ \hline
    $\mathbf{R}$                     & Optimized intermediate representation  \\ \hline
    $\mathbf{M}$                     & Mapping solution  \\ \hline
    $\mathbf{N}$                     & Post-mapping gate-level netlist   \\ \hline
    $\rule{0pt}{9pt}\tilde{A}^{i}_{j}$ & Filter of the graph  \\ \hline              
    $\mathbf{P}$                     & Positions of placed IR nodes  \\ \hline
    $\mathbb{P}$                     & The pin set of a cut  \\ \hline
    $\mathbb{N}$                        & The clustered nodes of a cut  \\ \hline
    $d_v,w_v,t_v,r_v,a_v$            & The current best value of delay, HPWL, total HPWL, RUDY, and area computed at node $v$ \\ \hline
    \end{tabularx}   
    \vspace{-4mm}
\end{table}

\subsection{Boolean Network and AIG}
\label{subsec:aig}
A Boolean network can be represented as a directed acyclic graph~(DAG), $G=(V,E)$, with node set $V$ and edge set $E$, where $V$ corresponds to logic gates (Boolean functions) and $E$ represents the connections among these gates.
This DAG can also be referred to as a primitive logic gate network.
Each node $v \in V$ has inputs (outputs), termed fanin (fanout). 
Furthermore, $TFI(v)$ ($TFO(v)$) denotes the transitive fanin (fanout) of node $v$, which includes all nodes that can reach $v$ through incoming (outgoing) edges.
Nodes without incoming edges serve as the primary inputs~(PIs) of the graph.
Similarly, nodes without outgoing edges are the primary outputs~(POs) of the graph.
Nodes with incoming edges implement Boolean functions. 
The level of a node $v$ is defined by counting the nodes along the longest structural path from any PI to $v$, inclusively. 
The cut $C$ of node $v$ includes a subset of nodes within the network, referred to as leaves, such that each path from the PIs to $v$ passes through at least one leaf.
Node $v$ is termed the root of the cut $C$.
The cut size is the number of its leaves, and the cut is deemed $k$-feasible if it contains no more than $k$ nodes.

AIG is a common type of DAG used in logic manipulation, where each node is a two-input AND gate and the dashed edges indicate the presence of inverters. Any Boolean network can be converted into an AIG by decomposing the sum of products~(SOPs) of the nodes, transforming the AND and OR gates in SOPs into two-input AND gates and inverters using DeMorgan's rule.
The quality of an AIG is typically evaluated on two primary metrics: its size (the total number of AND gates) and its depth (the level of the deepest node in the network)~\cite{06IWLS_Alan_ScalableLS}.
In this paper, the combinational portion of our IR is structured as an AIG.

\subsection{Technology Mapping}
\label{subsec:ls}
Technology mapping is the process of translating a Boolean network into a set of primitives defined in a technology library. 
Initially, the Boolean network is represented as a $k$-bounded network, known as subject graph, which comprises nodes, each with a maximum fanin of $k$. 
The subject graph is then mapped to standard cells through technology mapping.
AIGs are commonly used subject graphs. 
The mapping algorithm involves three primary steps:
(\romannumeral1)~identifying $k$-feasible cuts for each network node through a rapid enumeration procedure~\cite{98FPGA_pan_new}, (\romannumeral2)~associating these cuts with elements from the technology library through iterative mappings~\cite{97TODAES_benini_survey}, and (\romannumeral3)~creating a graph cover that optimizes a specific cost function while adhering to set constraints. 

\subsubsection{Delay-driven Mapping}
\label{subsubsec:ddm}
Delay-driven mapping seeks to optimize the timing performance by identifying structures with the best timing characteristics, thus minimizing the worst delay in the entire circuit~\cite{04ICCAD_chen_daomap}. 
In topological order, the mapper iteratively visits nodes and traverses every available supergate and cut for each node. 
Gates and cuts that offer the best timing performance are retained as candidates for the mapping solution.
\begin{owndefinition} The delay of a node $v$ (D($v$)) is the maximum delay among all paths from the PIs to leaves of $v$, plus the delay of the currently mapped standard cell ($\text{d}(v)$), defined as:
\label{def0}
    \begin{equation}
    \label{eq:delay}
        \text{D}(v)=\max_{i \in leaves(v)} \text{D}(i) + \text{d}(v),
    \end{equation}
    where $\text{d}(v)$ is zero for the PIs, and $i$ can be any leaf of $v$.
\end{owndefinition}
For this calculation, the cell delay D($v$) is treated as a fixed, constant value taken directly from the technology library. 
It doesn't account for timing variations caused by differing wire lengths or fanout loads, which are unknown at this stage.
After mapping is complete, a fast traversal from the POs to the PIs is conducted to gather information such as the total area and the worst path's delay of the mapping solution. 
Following the delay mapping, timing constraints are computed by back-propagating the worst delay from the POs to the PIs.
This back-propagation ensures that timing performance is maintained while optimizing other metrics.

\subsubsection{Area-driven Mapping}
\label{subsubsec:adm}
The area-driven mapping stage operates on the netlist while respecting all existing timing constraints.
For this, we employ a mapping algorithm that supports multi-output cells~\cite{23ICCAD_calvino_technology} and utilizes the concept of area flow~(AF) to guide its decisions~\cite{06TCAD_manohararajah_heuristics}.
AF provides an estimate of the total area of a partial mapping solution rooted at a specific node. 
Intuitively, the AF of a given node is calculated by taking the area of the gate matched at that node and adding a proportional share of the area from the logic cones that feed into it. 
The cost of each upstream gate is amortized across its fanouts, ensuring its area is not over-counted.
The formal definition is as follows:
\begin{owndefinition} The AF of a node $v$ (AF($v$)) is the approximate area of the circuit subgraph from the PIs up to $v$, defined as:
\label{def1}
    \begin{equation}
    \label{eq:af}
        \text{AF}(v) = A_n + \sum_{i \in leaves(v)} \frac{\text{AF}\left(best\_gate\left(i\right)\right)}{ \text{EstFanouts}\left(best\_gate\left(i\right)\right)},
    \end{equation}
    the area of the gate matched at node $v$ ($A_n$) is zero for PIs, $\text{leaves}(v)$ are the input nodes of the cut currently being evaluated at $v$, $best\_gate(i)$ is the optimal gate already matched at a leaf node $i$, and $\text{EstFanouts}$ is the estimated fanout count of the gate at leaf $i$, used to distribute its area cost among all the nodes it drives.
\end{owndefinition}
The algorithm traverses the circuit in topological order from the PIs. 
At each node, it selects the gate match that minimizes the resulting AF, thereby progressively building a solution with the smallest possible area footprint without violating timing.

\subsection{Place-and-route}
\label{subsec:pr}

A placement instance can be formulated as a graph with a set of objects (e.g., IOs, macros, and standard cells) and edges. The main objective of placement is to find a solution with minimized total wirelength subject to density constraints (i.e., the density does not exceed a predetermined value).
Recent research~\cite{19DAC_Lin_Dreamplace,22TODAES_Liu_graphplanner} has achieved a significant speedup by applying machine learning infrastructure to global placement.
This advancement facilitates access to physical information, such as cell positions and congestion, which can be used to provide an accurate evaluation of the synthesis result, accelerating the design closure.
After the refinement of detailed placement, 
global routing begins with the processing of technology files and the output from the placement stages, assigning routing resources and generating a routing guide. Then, it follows detailed routing, which conducts more fine-grained assignment for both signal and clock nets under specific constraints and the routing guide.
In this paper, we use OpenROAD~\cite{19PGMACTC_Ajayi_openroad} as our layout generation tool. 
\section{Our Approach}
\label{sec:over}
In this section, we introduce the \texttt{PigMap2} framework, a novel framework that guides combinational logic mapping using physical information such as wirelength and congestion derived from an initial placement.
This physically aware combinational mapping applies after SOTA sequential cell mapping for practical, real-world applications.
\texttt{PigMap2} is built on the open-source logic synthesis tool phyLS and can integrate seamlessly with full-flow tools like OpenROAD.

Technology mapping traditionally lacks physical awareness. 
While a gate-level placement contains valuable physical information, it reflects only one of many possible mapping solutions and may not be optimal. 
To overcome this limitation, \texttt{PigMap2} generates more robust physical constraints by performing an initial placement of the entire sequential circuit's IR, which encompasses both sequential and combinational logic. 
From this placement, \texttt{PigMap2} extracts the 2D coordinates of each node in the IR.
These coordinates are then used to generate multiple constraints, including the \emph{Half Perimeter Wire Length}~(HPWL) for wirelength estimation and \emph{Rectangular Uniform wire DensitY}~(RUDY)~\cite{07DATE_Spindler_Fast} for routing congestion analysis. 
In contrast to previous work focused on single-constraint optimization~\cite{24ICCAD_Pan_Physically}, \texttt{PigMap2} implements a comprehensive mapping algorithm that utilizes multiple physical constraints to improve final post-route delay and power consumption.

\begin{figure}[t]
    \centering
    \includegraphics[width=0.8\linewidth]{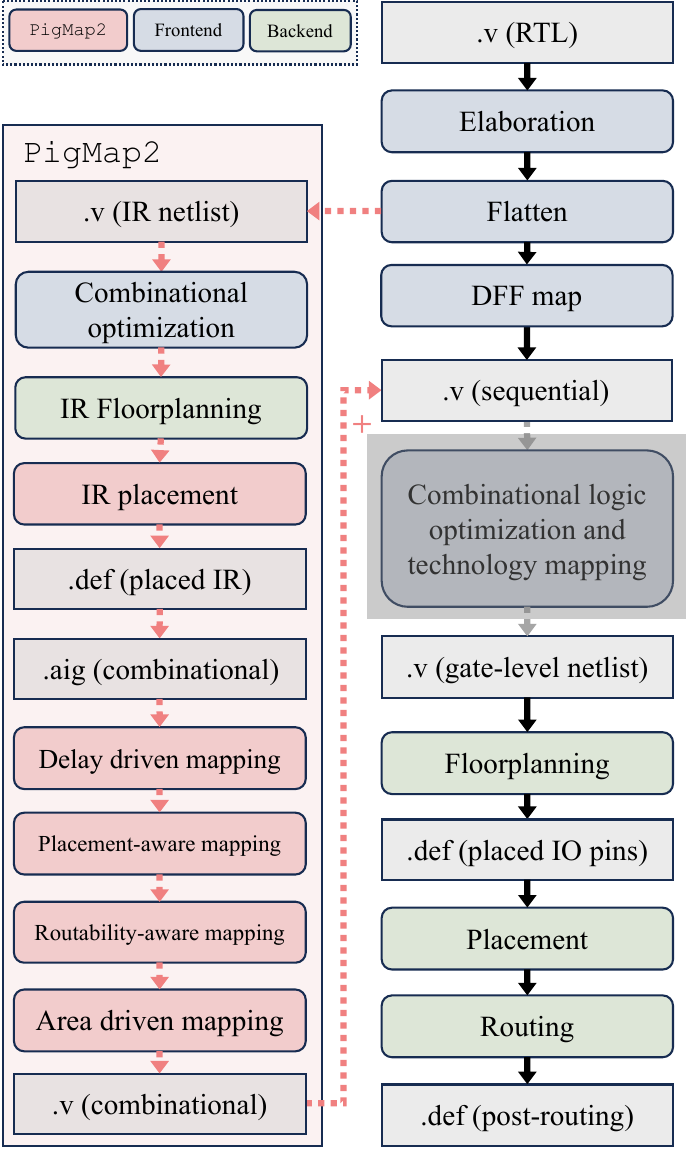}
    \caption{\texttt{PigMap2} flow of ASIC design.}
    \label{fig:patmflow}
    \vspace{-3mm}
\end{figure}

\begin{algorithm}[t]
    \footnotesize
    \caption{The \texttt{PigMap2} framework}
    \label{alg:PigMAP}
    \KwIn{Optimized IR $\mathbf{R}$, technology library $\mathbf{L}$}
    \KwOut{Gate-level netlist $\mathbf{N}$}
    Combinational logic~(AIG) netlist $\mathbf{N}_\mathbf{A}$, sequential logic netlist $\mathbf{N}_\mathbf{S}$ $\leftarrow$ \texttt{Unoptimized\_Map}($\mathbf{R}$) \;
    AIG position $\mathbf{P} \leftarrow$ \texttt{Place}($\mathbf{N}_\mathbf{A},\mathbf{N}_\mathbf{S}$); \Comment{Algorithm~\ref{alg:aigplace}}
    Initialize combinational mapping solution $\mathbf{M}$ \;
    \ForEach{node $v \in \mathbf{A}$}{ \Comment{Initialization data structures}
        $C_v \leftarrow$ \texttt{Cut\_Enumerate}($\mathbf{A},v$) \;
        $\mathbf{G}_v \leftarrow$ \texttt{Match\_Supergate}($\mathbf{L},C_v$)\; 
        $\mathbb{P}_c \leftarrow$ \texttt{Search\_Pin}($C_v$); \Comment{Algorithm~\ref{alg:search_pins}}
   }
    \Comment{Physically aware mapping (Algorithm~\ref{alg:paflow})}
    \ForEach{node $v \in \mathbf{A}$ in topological order}{ 
        $G_v \leftarrow$ \texttt{\textbf{Phy\_Map}}($\mathbf{A}, C_v, \mathbb{P}_c$)\; 
        Update physical constraint and best\_supergate $G_v$\;
   }
    \ForEach{node $v \in \mathbf{A}$ in reverse topological order}{
        $\mathbf{M} \leftarrow$ \texttt{Finalize\_Cover}($G_v$) \; 
   }
    $\mathbf{N}_\mathbf{A} \leftarrow$ \texttt{Generate\_Netlist}($\mathbf{M}$)\; 
    \textbf{return} $\mathbf{N}_\mathbf{A} + \mathbf{N}_\mathbf{S}$\;
\end{algorithm}

\begin{figure*}[t]
    \centering  
    \includegraphics[width=0.95\linewidth]{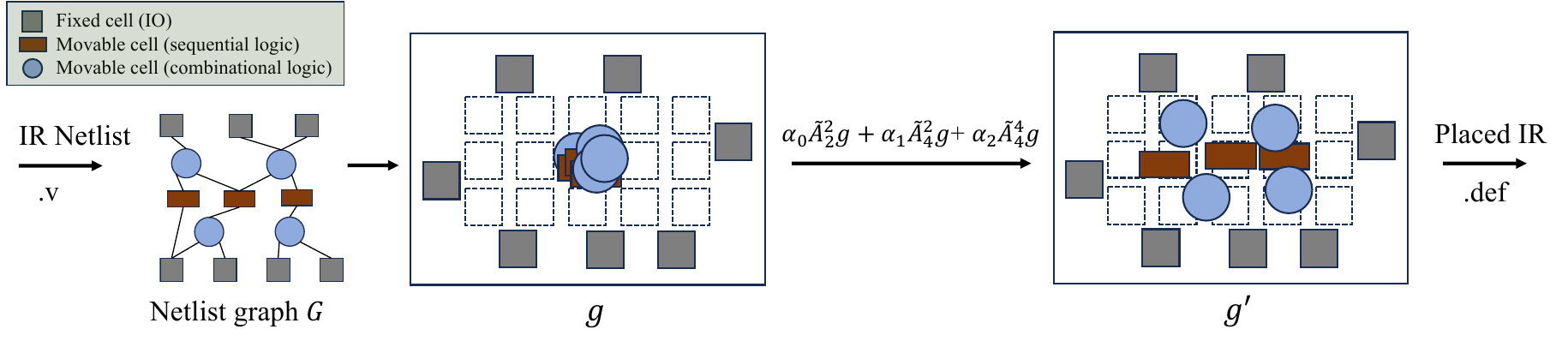}
    \caption{The workflow of IR placement process.}
    \label{fig:placer}
    \vspace{-3mm}
\end{figure*}

Algorithm~\ref{alg:PigMAP} details the \texttt{PigMap2} process, which transforms an IR of a circuit into a gate-level netlist.
As illustrated in the simplified EDA flow in Figure~\ref{fig:patmflow}, the input RTL is first elaborated and flattened into an IR. 
This IR is then processed in two parallel paths: \texttt{PigMap2} maps the combinational logic, while a SOTA method maps the sequential DFFs. 
Finally, these two resulting netlists are merged to form the complete design, which proceeds to back-end place-and-route.
Our contribution, \texttt{PigMap2}, replaces the traditional combinational mapping stage and comprises three core components:
\begin{itemize}[leftmargin=*,itemsep=3pt, topsep=2pt]
    \item \textbf{IR Placement}: \texttt{PigMap2} first performs combinational logic optimization on the IR and generates an initial gate-level netlist by directly mapping the optimized IR one-to-one. Next, we assign physical coordinates to every node in the IR. To achieve this, it first establishes a rough floorplan to determine the locations of I/O pins and macros. The placement process then considers all logic components, treating both combinational gates and sequential elements as IR nodes, to generate a complete spatial representation of the entire circuit. [Lines 1-2, Section~\ref{sec:ap}]
    \item \textbf{Physical Information Extraction}: After placement, \texttt{PigMap2} initializes the data structures of the mapper by attaching the IR locations to the corresponding logic nodes. Subsequently, cuts and suitable supergates are enumerated for each node. The potential location of each supergate is derived from the positions of its constituent nodes. To evaluate routability, wire width and pitch size are extracted to determine the tile size, which is then used for the congestion evaluation. [Lines 3-7, Section~\ref{sec:pi}]
    \item \textbf{Physical Information-Guided Mapping}: This core stage uses a multi-objective optimization strategy that refines the netlist through a sequence of steps. A key principle is that each step generates constraints to ensure subsequent optimizations do not degrade the metrics achieved in previous stages.
    First, an initial mapping is performed to optimize for timing, establishing a performance baseline.
    Guided by the physical data, this step improves the solution by minimizing wirelength. It specifically targets the HPWL of the critical path to enhance performance and the total HPWL to reduce power consumption.
    The netlist is then refined to mitigate routing congestion. Using a RUDY-based engine, this step evaluates routing demand and selects mapping solutions that reduce routing hotspots and potential overflows.
    Finally, the algorithm minimizes the total cell area while respecting all previously established timing, wirelength, and routability constraints to maximize the overall PPA.
    Once the combinational logic mapping is complete, the resulting netlist is merged with the separately mapped sequential logic to produce the final, PD-friendly netlist. [Lines 8-14, Section~\ref{sec:PigMAP}]
\end{itemize}

\section{Intermediate Representation Placement}
\label{sec:ap}
\texttt{PigMap2} initiates its physically aware mapping process with a fast, initial placement of the sequential circuit.
The IR of the circuit is comprised of all its components, including sequential cells like D-flip-flops~(DFF), as well as the entire combinational logic.
Crucially, these sequential cells are treated as physical anchors during this initial placement. 
By first determining the placement of these anchors, \texttt{PigMap2} establishes a spatial framework for the combinational logic that lies between them. 
This approach ensures that logic paths are physically constrained within the regions between their source and destination registers, providing critical location data for the subsequent, more detailed gate mapping phase.

However, modern analytical placers, which treat placement as a nonlinear optimization problem, still require significant time to produce a fully optimized placement.
Fortunately in \texttt{PigMap2}, a fully optimized placement is not always necessary.
\texttt{PigMap2} only requires the IR placement to provide a global physical context that captures the topological relationships and the potential distribution of all cells (both combinational and sequential) on the core.
To achieve rapid iteration and efficient placement generation, \texttt{PigMap2} utilizes a graph convolution-based placer to accelerate the process and effectively generate optimized placement results.
This graph convolution placer, an in-house version akin to the work in~\cite{22TODAES_Liu_graphplanner}, focuses on minimizing total wirelength and component overlap.
This method significantly accelerates the placement process, translating connectivity data into practical, spatially aware placement solutions.

\begin{algorithm}[t]
    \footnotesize
    \caption{IR Placement Algorithm}
    \label{alg:aigplace}
    \KwIn{IR $\mathbf{R}$}
    \KwOut {Placement result $\mathbf{P}$}
    $\mathbf{N}_\mathbf{A}, \mathbf{N}_\mathbf{S} \leftarrow$ \texttt{One2one\_Map}($\mathbf{R}$)\;
    An undirected weighted graph $G=(V,E) \leftarrow$ $\mathbf{N}_\mathbf{A}, \mathbf{N}_\mathbf{S}$\;
    Set initial locations $g$ of cells $v \in V$. The movable cells are placed at the center of the placement region and $1^T g^{(i)}=0$\;
    Fixed cells are set at their predetermined locations\;
    \ForEach{cell $g \in G$}{
        Compute optimized cell locations $g^{'} = \alpha_{0}\tilde{A}^{2}_{2}g + \alpha_{1}\tilde{A}^{2}_{4}g + \alpha_{2}\tilde{A}^{4}_{4}g$\;
   }
    $\mathbf{P} \leftarrow G$\;
    \textbf{return} $\mathbf{P}$\;
\end{algorithm}

\begin{figure}[t]
    \centering  
    \subfigbottomskip=5pt 
    \subfigcapskip=-3pt 
      \subfigure[Network]{
      \label{fig:aig1}
      \includegraphics[width=0.75\linewidth]{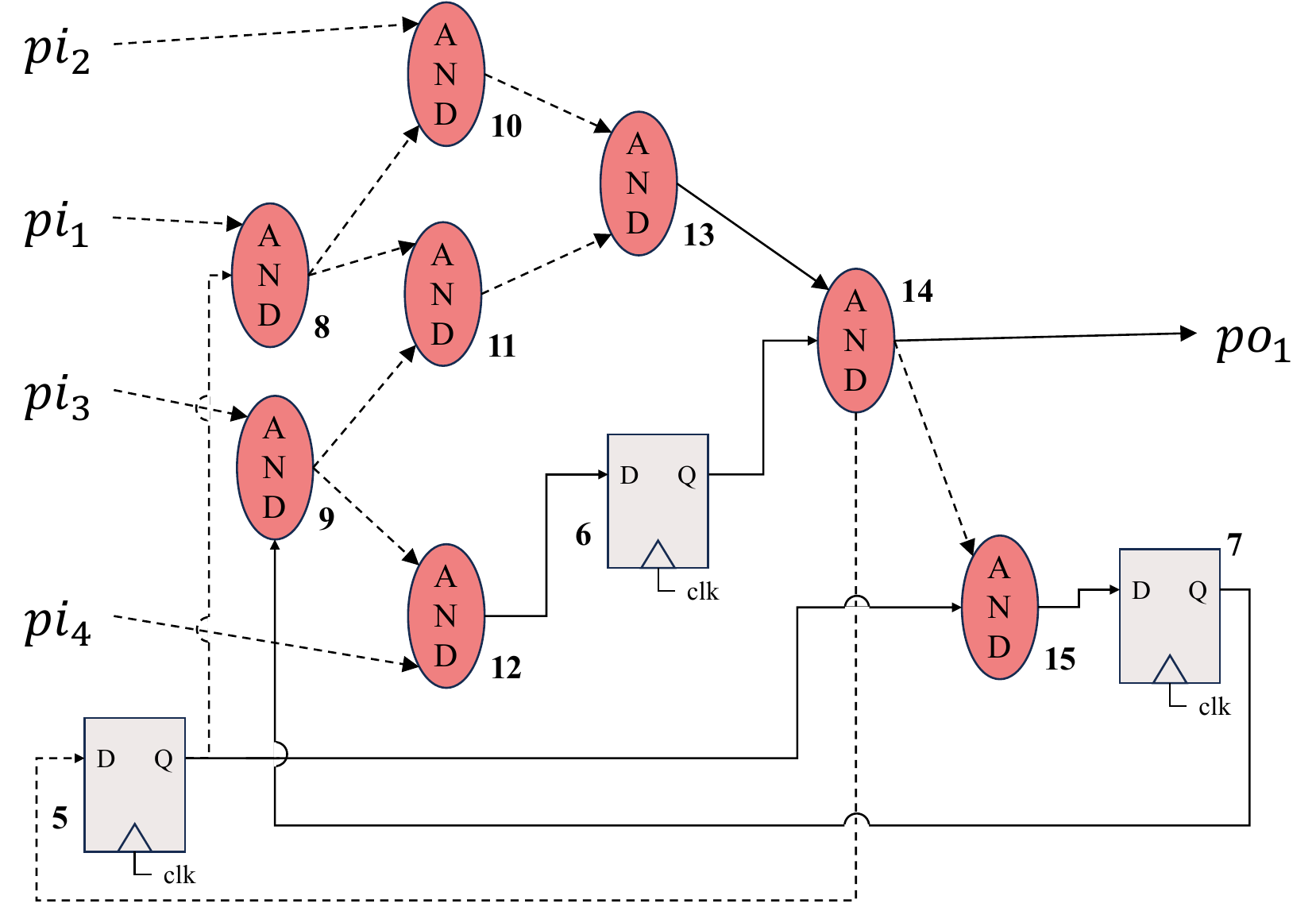}}
      \subfigure[Final cell locations]{
      \label{fig:aig6}
      \includegraphics[width=0.65\linewidth]{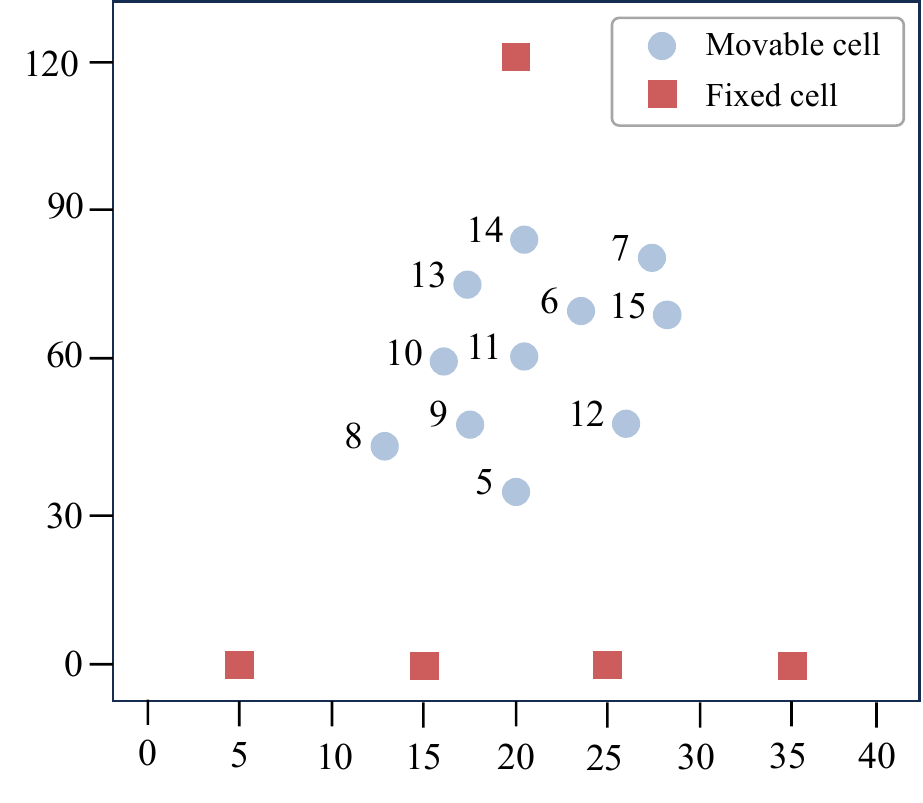}}
    \caption{IR placement of IWLS'05 benchmark S27.}
    \label{fig:aig}
    \vspace{-3mm}
\end{figure}

The process of the IR placement is detailed in Algorithm~\ref{alg:aigplace} and Figure~\ref{fig:placer}. 
The entire process is illustrated with the example shown in Figure~\ref{fig:aig}, where the IR $\mathbf{R}$, representing the full sequential circuit, has 4 inputs \{$pi_1$, $pi_2$, $pi_3$, $pi_4$\}, 1 output \{$po_1$\}, 3 sequential logic nodes \{$5, 6, 7$\}, and 8 combinational logic nodes \{$8, 9, 10, 11, 12, 13, 14, 15$\}, as shown in Figure~\ref{fig:aig1}. 
To begin the IR-based placement process, initial floorplanning is required.
We first model each node in the $\mathbf{R}$ as a corresponding standard cell [Line 1].
For instance, an AND gate is treated as a 2-input AND cell, and a DFF node is considered a DFF cell. 
Since \texttt{PigMap2} focuses on selecting supergates for combinational logic, we only need to gather physical information for nodes. 
Therefore, the dashed edges of the AIG are omitted from this stage. 
This floorplan is implemented using OpenROAD, which dynamically defines the core area based on the total standard cell area and the distribution of I/O pins.
Following this setup, the netlist is converted into a weighted graph $G=(V,E)$ using the clique net model~\cite{05ISPD_Viswanathan_Fastplace} [Line 2].  
Next, the placer randomly places the movable cells following a Gaussian distribution, while fixed cells are placed at their predetermined locations [Lines 3-4].   
The placer computes optimized cell locations $g^{'}$ as follows:
\begin{equation}
\label{eq:aigplace}
    \begin{aligned}
        \tilde{A}^{i}_{j} &= ((D+jI)^{-\frac{1}{2}} (M+jI) (D+jI)^{-\frac{1}{2}})^i, \\
        g^{'}             &= \alpha_{0}\tilde{A}^{2}_{2}g + \alpha_{1}\tilde{A}^{2}_{4}g + \alpha_{2}\tilde{A}^{4}_{4}g,
    \end{aligned}
\end{equation}
where $\alpha_i$ are weight coefficients that determine the balance between globally smooth and locally detailed signal information, $M = w_{i,j} \in \mathbb{R}^{N \times N}$ is the adjacency matrix of $G=(V,E)$ with $w_{i,j} = 1$ if node $n_i$ and $n_j$ are connected by edges and $w_{i,j} = 0$ otherwise, $D = diag(d_1,d_2,...,d_n) \in \mathbb{R}^{N \times N}$ represents the degree matrix of $M$ with $d_i = \sum_{n_j \in V} w_{i,j}$, and $g$ represents the initial cell locations.
We refer to $\tilde{A}^{2}_{2}$ as a high-pass filter, enabling the capture of local, fine-grained information within the graph structure.
$\tilde{A}^{2}_{4}$ corresponds to a medium-pass filter, and $\tilde{A}^{4}_{4}$ is a low-pass filter, primarily preserving low-frequency signals to emphasize global smoothness and overall structure in the placement solution [Lines 5-6].

This process establishes a correlation between topology, interconnects, and the potential physical distribution of the entire circuit IR, enabling direct guidance for the subsequent mapping of the combinational logic.
Figure~\ref{fig:aig6} shows a special case that illustrates the additional information introduced by IR placement: while in the original IR, nodes $14$ and $15$ might appear the closest, the placement reveals that nodes $14$ and $6$ are actually spatially closer.

\section{Physical Information Extraction}
\label{sec:pi}  
In this section, we first introduce the initialization of the mapping data structures. 
Then, we present the methods for estimating two critical physical constraints, including wirelength and routability, from the IR placement. The estimation runs iteratively in the subsequent physical information guided mapping.

\subsection{Data Structure Initialization}
\label{subsec:dsi}
The preparation stage of mapping is similar to the conventional mapping flow.
\texttt{PigMap2} constructs cuts by grouping the transitive fanins of each node in the AIG.
Then, supergates that match the corresponding cut function from the cell library are attached to the cut. 
These two stages iterate over the entire AIG in topological order.
For each cut, \texttt{PigMap2} searches for its ``pins'' and clustered nodes.
``Pins'' are defined as the parent nodes of the cut leaves.
Clustered nodes are defined as the nodes that are not leaves of the cut but are both transitive fanin of the root and transitive fanout of the leaves.
Algorithm~\ref{alg:search_pins} elaborates this search process.
The search begins with the root of the cut and recursively visits its children to check if they are leaves and add all visited nodes into the group of clustered nodes. 
The nodes whose children are marked as leaves are collected into the ``pin'' set of the corresponding cut.

\begin{algorithm}[t]
    \footnotesize
    \caption{\texttt{Search\_Pin} Algorithm}
    \label{alg:search_pins}
    \KwIn{node $v$, cut $C$, clustered nodes $\mathbb{N}$, and depth limit $l=0$}
    \KwOut{pins $\mathbb{P}$ and clustered nodes $\mathbb{N}$}
    $\mathbb{N} \leftarrow v$\;
    \If{$l > $ limit level of search depth $limit$}{
        \textbf{return} $\mathbb{P}$\;
   }
    \If{$v \in visited\_nodes$}{
        \textbf{return} $\mathbb{P}$\;
   }
    $l \gets l + 1$ \;
    \If{size($\mathbb{P}$) == 0}{
        $\mathbb{P} \leftarrow$ root of $C$ \;
   }
    \ForEach{child $\in v$}{
        $in\_cut \gets false$\;
        $visited\_nodes \leftarrow$ $child$\;
        \If{$child$ in $C$}{
            $in\_cut \gets true$\;
       }
        \eIf{$in\_cut == false$}{
            \If{$l > limit - 1$}{
                $\mathbb{P} \leftarrow$ $child$\;
                \textbf{return} $\mathbb{P}$\;
           }
            $\mathbb{P} \leftarrow$ \texttt{Search\_Pin}($child$, $C$, $l$, $\mathbb{N}$)\;
       }{
            $\mathbb{P} \leftarrow v$\;
            \textbf{return} $\mathbb{P}$\;
       }
   }
\end{algorithm}

\begin{figure}[t]
    \centering  
    \subfigbottomskip=1pt 
    \subfigcapskip=-5pt 
      \subfigure[pins \{$10$\} of cut \{$2,8$\}]{
      \label{fig:pin1}
      \includegraphics[width=0.48\linewidth]{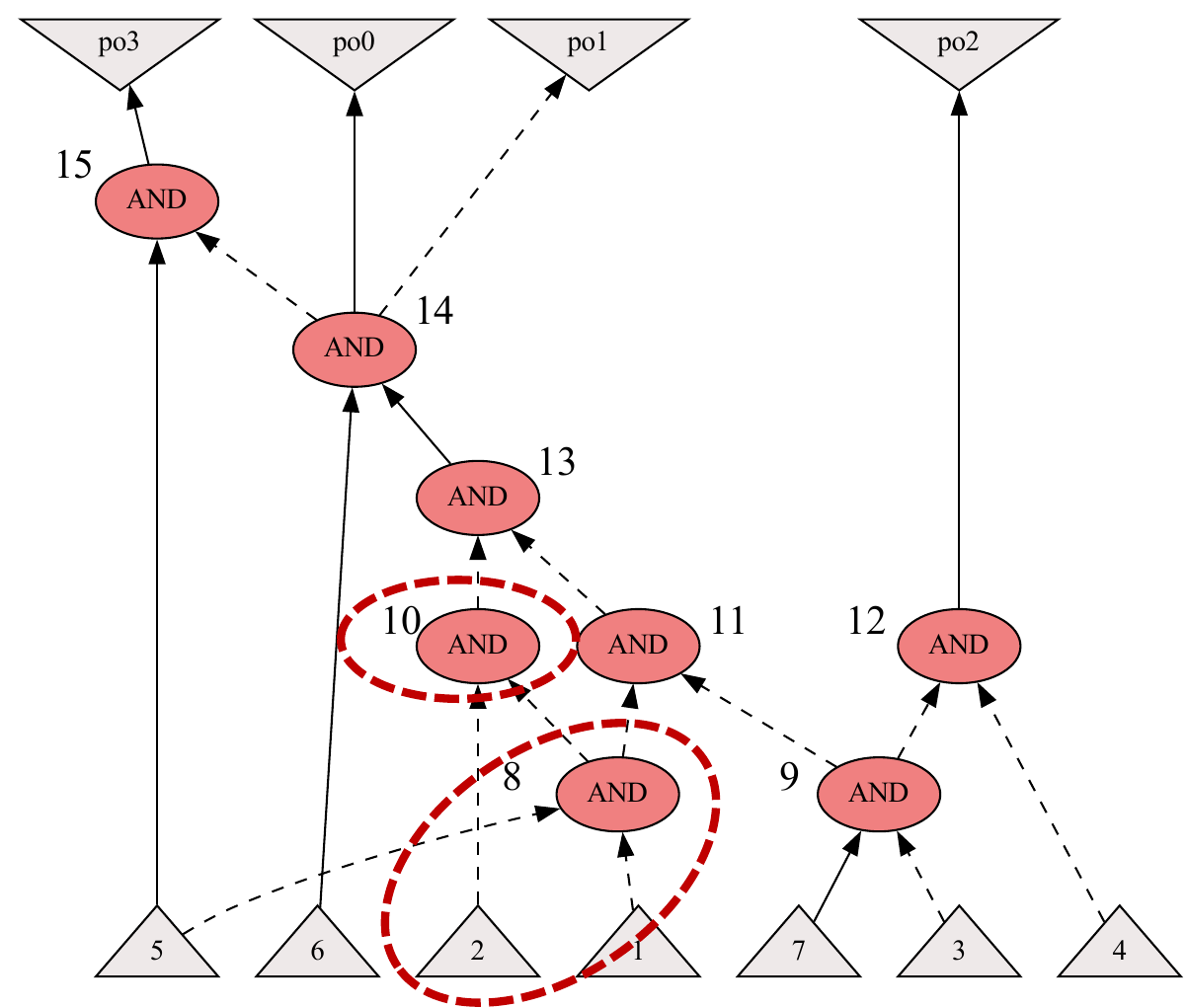}}
      \subfigure[pins \{$8,10$\} of cut \{$1,2,5$\}]{
      \label{fig:pin2}
      \includegraphics[width=0.48\linewidth]{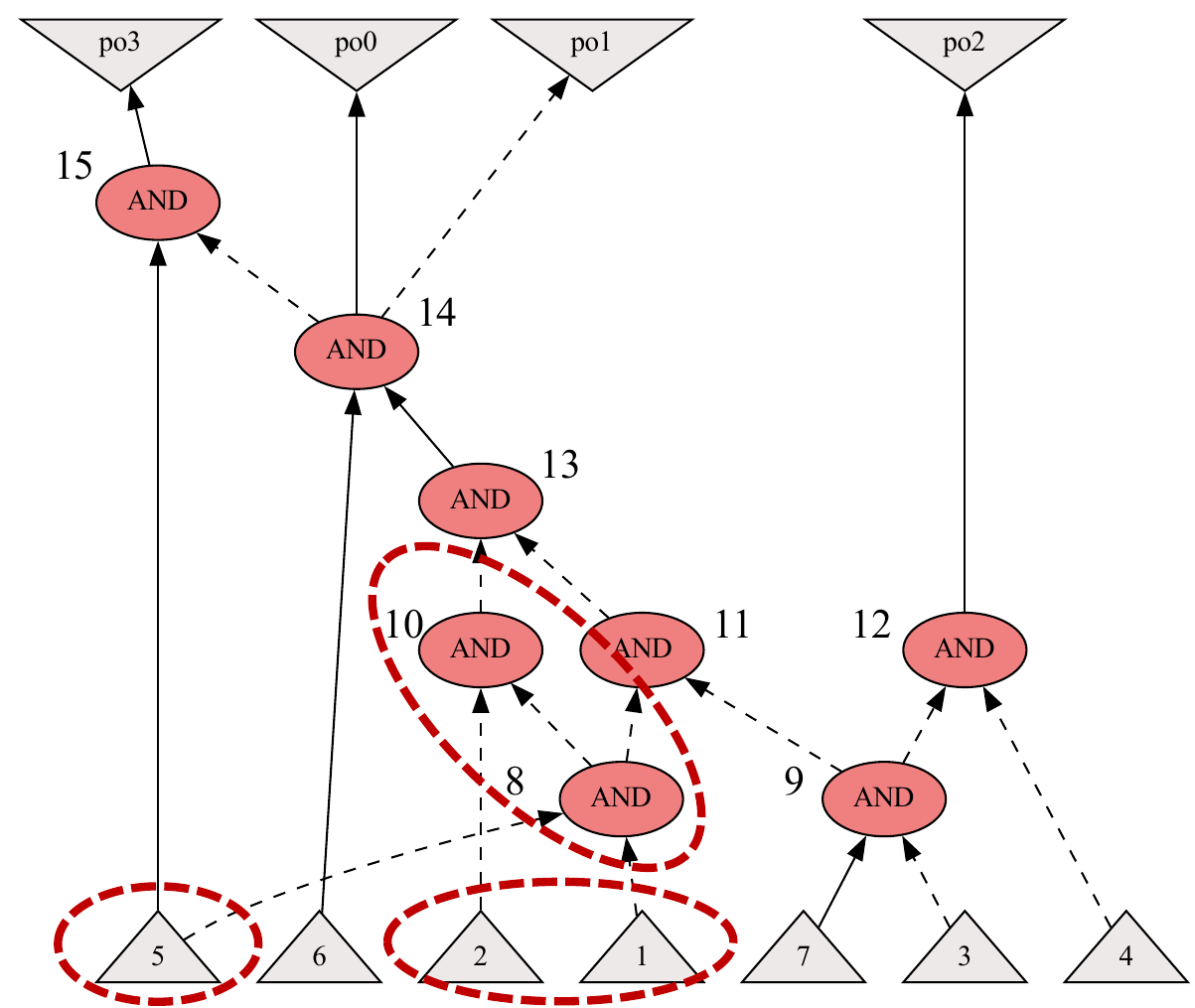}}
    \caption{Example of searching pins of node $10$ of S27.}
    \label{fig:pin}
    \vspace{-5mm}
\end{figure}

For generality, we take a sequential circuit as an example to illustrate the pin search process in Figure~\ref{fig:pin}, which depicts the AIG portion of the S27 benchmark in Figure~\ref{fig:aig1}.
Since the benchmark includes three DFFs, the corresponding AIG is augmented with three extra PIs and POs to preserve the overall circuit functionality and enable optimization for the logic part as a whole combinational circuit.
For instance, we conduct a pin search for node $10$ in Figure~\ref{fig:pin}, which has two different cuts, \{$2,8$\} and \{$1,2,5$\}, 
and node $14$ which has a cut \{$2,6,8,9$\}.
The current node is first grouped in the clustered node set $\mathbb{N}$ [Line 1],
and the root (node $10$) is considered as one of the ``pins'' first [Lines 7-8].
Subsequently, the search recursively traverses from the root to lower levels, checking if the visiting node's children are the cut's leaves [Lines 9-21]. 
Thus, the cut \{$2,8$\} has only one pin and one clustered root, which is node $10$ itself.
If one of the children is a leaf, the visiting node is considered a ``pin'' of the cut [Lines 12-13]; 
otherwise, the search recursively continues to the next level [Lines 14-18]. 
So for the cut \{$1,2,5$\}, the search descends from the root $10$ to node $8$, and forms the ``pin'' set \{$8,10$\} for this cut and clustered node set \{$8,10$\}.
If we consider the cut \{$2,6,8,9$\} of node $14$, the pin set is \{$10,11,14$\} and the clustered node set is \{$10,11,13,14$\}.
During the search, we mark each visited node to avoid redundant searches at the same node [Line 11],
and a search validation check stops the search early when encountering invalid cuts [Lines 2-3] or already visited nodes [Lines 4-5], avoiding compute overhead.
After all ``pins'' and clustered nodes are collected, \texttt{PigMap2} stores the cut and its corresponding data structures.
The potential position of each supergate corresponding to its cut is computed by averaging the coordinates of all the ``pins'' in the cut.

\subsection{Estimation for Physical Information}
\label{sec:epi}
Following IR placement, \texttt{PigMap2} calculates physical constraints for each cut. 
These constraints fall into two categories: placement-aware and routability-aware.

\subsubsection{Placement-aware Constraints}
\label{subsubsec:wl}
To achieve placement awareness, \texttt{PigMap2} computes two predictive wirelength metrics, which we term ``virtual'' wirelength.
These metrics are calculated using the HPWL model based on the potential node coordinates derived from the initial IR placement.
This virtual wirelength serves as a guiding heuristic during the mapping stage.
In contrast to the traditional post-route wirelength, this predictive metric provides an early estimate.
By optimizing for a lower virtual wirelength, \texttt{PigMap2} aims to generate a netlist that is structured to achieve a shorter actual wirelength in the final design.
The two virtual wirelength constraints are formally defined as follows:
\begin{owndefinition} 
    \label{def2}
    {\bf Maximum wirelength constraint}: Suppose the mapper is visiting $g_{c_n}$ of cut $c_n$ for node $n$ with $l$ fanins, the $i^{th}$ leaf of cut $c_n$ is $c_{n,i}$.
    The previously matched best cut and best supergate of node $c_{n,i}$ are $c_{c_{n,i}}$ and $g_{c_{n,i}}$, respectively.
    Without loss of generality, we denote $g_{c_n}$ as $g_n$ for simplicity.
    The coordinates of supergate $g_n$ are $g_n.x$, $g_n.y$.
    The maximum wirelength constraint of $g_{c_n}$ is the maximum HPWL among all paths set off from $g_{c_n}$ to every accessible PI, defined as:
    \begin{small}
        \begin{align}
        \label{eq:maxwl}
        \textrm{MW}(g_n) = \max_{1 \le i \le l} \big(&\,|g_n.x - g_{c_{n,i}}.x| \notag \\
        & + |g_n.y - g_{c_{n,i}}.y| + \text{MW}(g_{c_{n,i}}) \big),
        \end{align}
    \end{small}
    where $\text{MW}(g_{c_{n,i}})$ is the maximum HPWL of the best supergate matched for node $c_{n,i}$ in preceding iterations.
\end{owndefinition}
    
\begin{owndefinition} 
    \label{def3}
    {\bf Total wirelength constraint}: The total wirelength from the visiting node $n$ to the PIs is computed by aggregating the discounted HPWL of all paths traced through the leaf nodes, defined as:
    \begin{small}
        \begin{align}
            \label{eq:totalwl}
            \text{TW}(g_n)=\sum_{1 \le i \le l} & |g_n.x-g_{c_{n,i}}.x|  \notag \\
            & +|g_n.y-g_{c_{n,i}}.y|+\frac{\text{TW}(g_{c_{n,i}})}{\text{ERef}},
        \end{align}
    \end{small}%
    where the discount factor ERef accounts for the estimate of fanout number driven by node $c_{n,i}$ to prevent redundant calculations of total HPWL for sub-circuits with multiple fanouts. 
\end{owndefinition}

The maximum wirelength constraint is designed to optimize the worst-case wirelength of the mapped netlist, which contributes to the worst timing performance, while the total wirelength constraint is formulated in order to reveal the routing demand of the circuit, which strongly correlates with the power consumption of the circuit.
In the subsequent mapping process, these two metrics are used to evaluate the quality of supergate matching in Section~\ref{subsec:pam}.

\subsubsection{Routability-aware Constraints}
\label{subsubsec:rudy}
\begin{figure*}[t]
    \centering  
    \subfigbottomskip=1pt 
    \subfigcapskip=-5pt 
      \subfigure[pins \{$10$\} of cut \{$2,8$\}]{
      \label{fig:exam1}
      \includegraphics[width=0.25\linewidth]{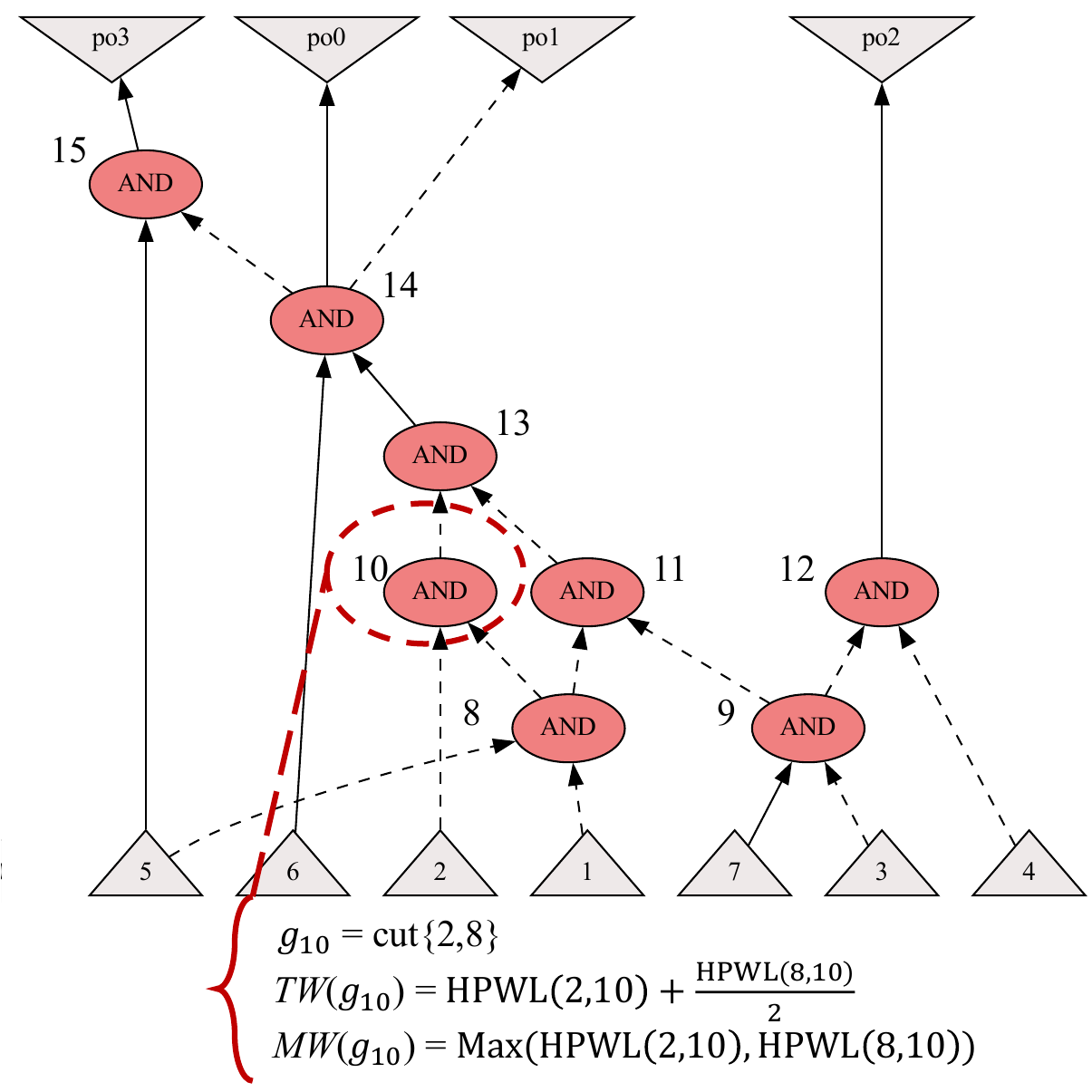}}
      \subfigure[pins \{$8,10$\} of cut \{$1,2,5$\}]{
      \label{fig:exam2}
      \includegraphics[width=0.25\linewidth]{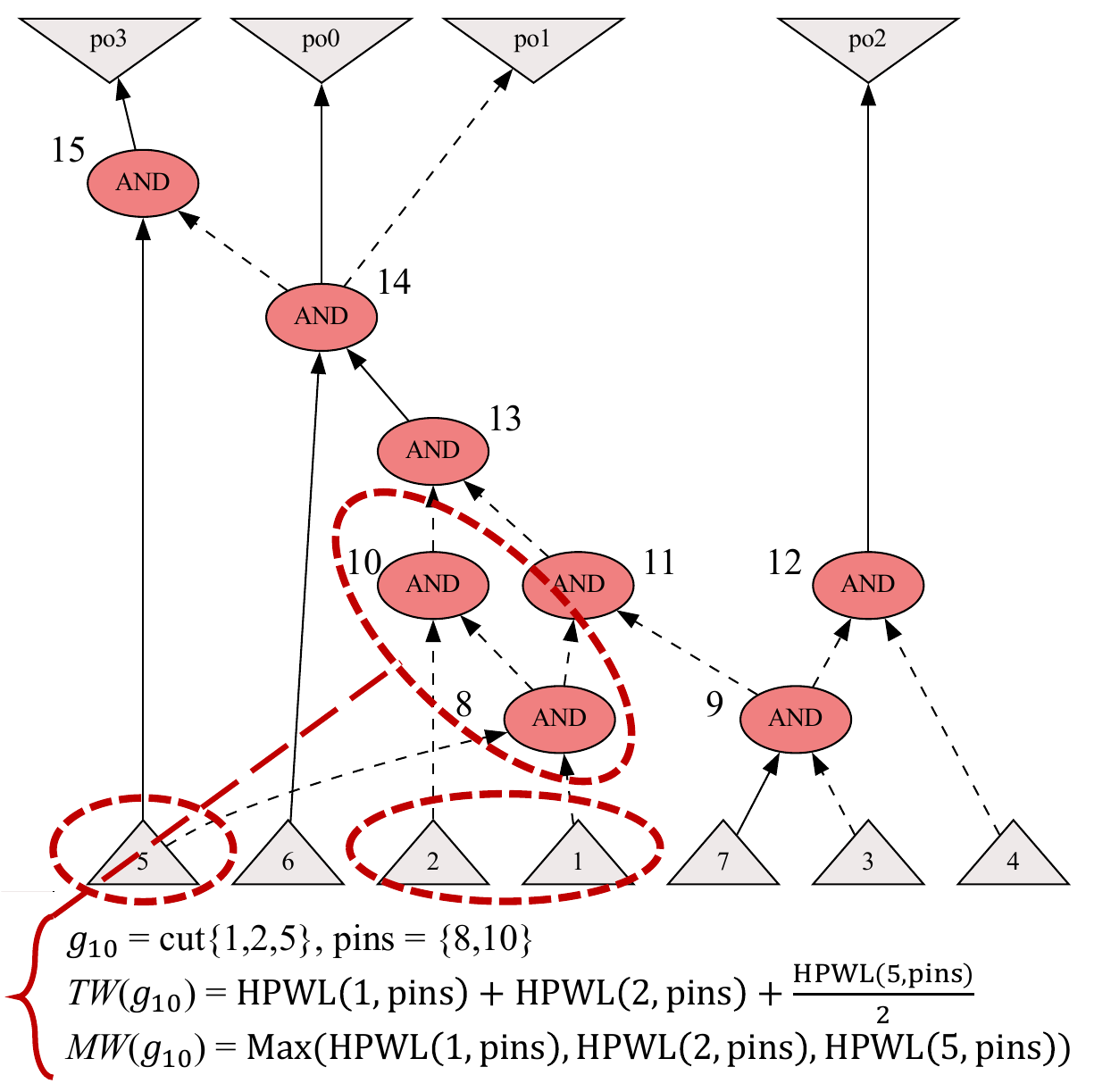}}
      \subfigure[The RUDY]{
      \label{fig:exam3}
      \includegraphics[width=0.25\linewidth]{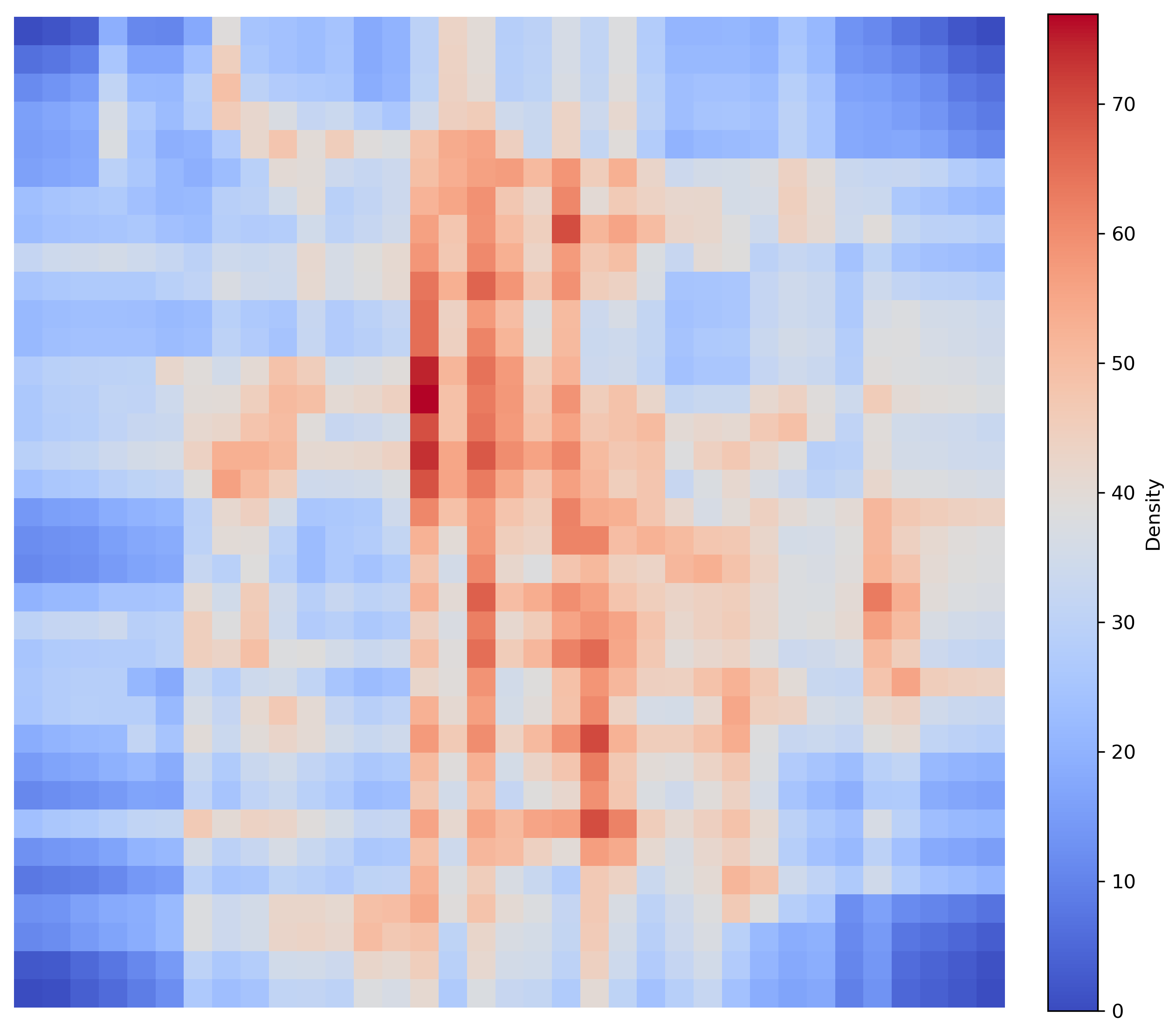}}
    \caption{An example of physical information calculation.}
    \label{fig:exam}
    \vspace{-3mm}
  \end{figure*}

Based on the mapping solution results from the wirelength-driven optimization, \texttt{PigMap2} proceeds to refine the solution by detecting its routing hotspots via congestion estimation.
\texttt{PigMap2} employs RUDY to estimate routing congestion across the design.  
RUDY estimates routing demand spatially for each net~\cite{18ICCAD_xie_routenet}. 
We first parse the technology file to extract the wire width and pitch size, thereby setting a virtual tile size and corresponding wire volume.
Then, \texttt{PigMap2} computes the RUDY for each tile as:
\begin{owndefinition} 
    \label{de4}
    {\bf Routability constraint}: Given a placement of cells, the RUDY for a specific net is determined by uniformly distributing the estimated wire volume of that net within its bounding box.
    For the $k^{th}$ net, let its bounding box be defined by \{$x^{k}_{min},x^{k}_{max},y^{k}_{min},y^{k}_{max}$\}.
    The RUDY for this net at a given location ($x,y$), denoted as $\text{RUDY}^k(x,y)$, is computed as:
    \begin{small}
        \begin{equation}
        \label{eq:rudy}
            \begin{aligned}
                w^k &= x^{k}_{max} - x^{k}_{min}, h^k = y^{k}_{max} - y^{k}_{min}, \\
                c^k &= \begin{cases} 1 & x \in [x^{k}_{min},x^{k}_{max}], y \in [y^{k}_{min},y^{k}_{max}] \\ 0 & otherwise \end{cases}, \\
                & \text{RUDY}^k(x,y) \propto c^k \frac{{w^k + h^k}}{{w^k \times  h^k}},
            \end{aligned}
        \end{equation}
    \end{small}%
    where $w^k$ and $h^k$ represent the width and height of the bounding box for net $k$, and $c^k$ is an indicator function that is 1 within the bounding box of net $k$ and 0 outside.
    Thus, the RUDY of tile $t$ with bounding box \{$t.x_{\max}, t.x_{\min}, t.y_{\max}, t.y_{\min}$\}, denoted as $\text{RUDY}(t)$, is computed by aggregating the RUDY contributions of all $K$ nets within the area of its bounding box:
    \begin{small}
        \begin{equation}
        \label{eq:rudy2}
            \text{RUDY}(t) = \sum_{k=1}^{K} \iint\limits_{s^t} \frac{\text{RUDY}^k(x, y)}{a_{s_t}}\,dx\,dy,
        \end{equation}
    \end{small}%
    where $s^t$ is the domain within the bounding box of tile $t$ and $a_{s_t}$ is its area.
\end{owndefinition}
Figure~\ref{fig:exam3} shows an example of RUDY computed on the S27 benchmark with the ASAP7 technology. The darker the color, the higher the estimated congestion.
We can see that the virtual tiles are set to be rectangular and the RUDY distribution is discrete on a tile-by-tile basis.

\section{Physical Information-Guided Mapping}
\label{sec:PigMAP}
In this section, we introduce our core algorithm: physical information guided technology mapping.
Following the initialization of the mapping data structures, four iterative rounds of mapping optimization are performed in the following order: 
(\romannumeral1)~delay-driven mapping, (\romannumeral2)~placement-aware mapping, (\romannumeral3)~routability-aware mapping, and (\romannumeral4)~area-driven mapping.
The first delay-driven mapping is performed in the manner of traditional depth-oriented mapping in \cite{07ICCAD_alan_priorityMapping,98FPGA_pan_new}, which iterates over every node, greedily selecting the supergate that contributes the least path delay, 
while path delay is defined as the worst path delay aggregated from the visiting node to the PIs.
Area is globally optimized as soon as the timing constraints are obtained.
The second mapping round also iterates over every node, but it focuses on optimizing the predefined placement-aware metrics, including area, maximum wirelength, and total wirelength, while preserving the timing constraints from the previous round.
With the intermediate mapping solution, the third mapping round refines the routability issues by introducing routability-aware mapping.
Eventually, the last round of traditional area-driven mapping flow exactly computes the area induced by the current mapping solution and greedily selects the supergate that minimizes the area of the current solution in order to reduce the area overhead from previous flows.
Each time the mapper traverses the entire logic network, the delay of the maximum  path is recorded,
and a backpropagation from the POs to the PIs then traverses the logic network level by level to generate the timing constraints at each node.
We provide a detailed elaboration of our proposed flows in the following subsections.

\begin{algorithm}[t]
    \footnotesize
    \caption{Placement-aware Mapping Algorithm}
    \label{alg:paflow}
    \KwIn{Optimization strategy $\mathbf{S}$, AIG $\mathbf{A}$, target node $n$}
    \KwOut{Mapping solution $\mathbf{M}$}
    \ForEach{non-PI node $n$ of $\mathbf{A}$ in topological order}{
        \ForEach{phase}{
            Initialize $wl, total\_wl, delay, area \leftarrow \infty$\;
            \ForEach{cut of $n$}{
                $\mathbf{P} \leftarrow$ \texttt{computePosition}($cut$)\;
                \ForEach{gate in \texttt{supergate}($cut$)}{
                    $current\_delay \leftarrow D\left(n, gate, cut\right)$\;
                    $current\_area \leftarrow \textbf{area}(n, gate, cut)$\;
                    $current\_MW \leftarrow$ \text{MW}($n, gate, cut$)\;
                    $current\_TW \leftarrow$ \text{TW}($n, gate, cut$)\;
                    \If{\texttt{setConstraint}($\mathbf{S}$)}{
                        \textbf{continue}\;
                   }
                    \If{\texttt{comparePara}()}{
                        $total\_wl \leftarrow current\_total\_wl$\;
                        $wl \leftarrow current\_wl$\;
                        $best\_gate \leftarrow gate$\;
                        $delay \leftarrow current\_delay$\;
                        $area \leftarrow current\_area$\;
                   }
               }
           }
            \If{\texttt{comparePara}()}{
                \texttt{matchSel}($n$, $wl$, $total\_wl$, $best\_gate$, $delay$, $area$)\;
           }
       }
   }
    \textbf{return} $\mathbf{M}$\;
\end{algorithm}

\subsection{Placement-aware Mapping Flow}
\label{subsec:pam}
Algorithm~\ref{alg:paflow} presents the details of the placement-aware mapping process.
As mentioned, the mapper iterates over each node in the AIG in topological order [Line 1].
At each node, two matching processes, corresponding to two different phases of the function, are performed [Line 2].
In each phase, the mapper goes through all the supergates of the current node to determine which one to select. 
With the technology library, the worst path delay, aggregated from the current node to the PIs, is easily computed. 
The supergates that yield a worse delay than the timing constraint given by the previous round are excluded from the mapping process [Lines 11-12].
The remaining supergates are then evaluated based on the placement-aware metrics: maximum wirelength~($MW$) and total wirelength~($TW$), which are described in Section~\ref{subsubsec:wl} [Lines 9-10].
Figure~\ref{fig:exam} illustrates the supergate selection based on wirelength. 
Considering node $10$ and its cut \{$1,2,5$\}, 
if the optimization goal is $MW$-optimal, the $MW$ calculation for node $10$ is calculated as the maximum HPWL of paths from the gravity center of pins \{$8,10$\} to the leaf nodes \{$1,2,5$\}, plus the maximum $MW$ of the leaves. 
Equation~(\ref{eq:maxwl}) defines $MW$ in detail.  
Similarly, if the optimization goal for node $10$ with cut \{$2,8$\} is $TW$-optimal, the $TW$ for node $10$ will be the total HPWL from the pin \{$10$\} to the leaf nodes \{$2,8$\}, plus $TW$ of the leaves, as defined in Equation~(\ref{eq:totalwl}).  
It is also important to note that since node $8$ serves as a fanin for both nodes $10$ and $11$, the $TW$ contribution from node $8$ is halved when computing $TW$ for its fanouts.
This halving serves as a discount to more precisely allocate the power consumption impact and avoid overcounting shared wirelengths.
In addition to the biased scheme provided in previous works~\cite{24ICCAD_Pan_Physically}, \texttt{PigMap2} introduces a more comprehensive criterion for supergate selection.
Since $MW$ and $TW$ respectively constitute important parts of the overall timing performance and the power consumption, we propose to use a hyperparameter $\lambda$ to balance the two metrics as: $tr_v = \lambda \cdot MW + (1-\lambda) \cdot TW$.
According to the resultant metrics of delay, area, and wirelength, the best supergate is selected.
Metrics and indices related to the best supergate are recorded for subsequent access by higher-level nodes.

\subsection{Routability-aware Mapping Flow}
\label{subsec:ram}
Following the placement-aware mapping, \texttt{PigMap2} proceeds to the routability-aware mapping flow to refine the routability of the current mapping solution in order to reduce the effectiveness degradation caused by routing issues.
This flow first computes the potential congestion of the entire current mapping solution, and then goes through each node, evaluating all possible supergates in terms of its potentially introduced congestion.

The nodes in the logic network have been matched with a supergate after previous mapping rounds.
On this basis, \texttt{PigMap2} traverses the logic network to generate a virtual gate-level netlist through covering the graph in reverse topological order.
During covering, the nodes selected to be covered by a supergate are marked and recorded as the binding roots of all the clustered nodes in $\mathbb{N}$ of the corresponding cut. 
Eventually, each node $n$ has a binding root group, denoted as $\text{BR}_{n}$.
The ``supergates'' in the resultant netlist are actually LUT nodes of standard cells without actual shape and area.
The only physical information they have is the potential position of the supergate.
Given the potential positions of the supergates and IOs, and the connectivity of the netlist, 
the congestion map is generated by computing the RUDY of each tile on the core, as illustrated in Section~\ref{subsubsec:rudy}.
Similar to the placement-aware mapping flow, \texttt{PigMap2} also traverses all available supergates for each node in the logic network. 
The supergates that do not meet the timing constraints or terribly diminish the weighted wirelength are discarded in advance.
The remaining supergates are then evaluated based on the potential congestion they would introduce to the current mapping solution.
During the matching of supergate $g_{c_n}$ for cut $c_n$ of node $n$,
the mapper computes the potential congestion introduced by the $g_{c_n}$ in four steps: 
(\romannumeral1)~find the binding roots of the node $\mathbb{N}$ and their current mapped gates $G_{\mathbb{N}}$,
(\romannumeral2)~temporarily remove all the RUDY induced by the gates of $G_{\mathbb{N}}$,
(\romannumeral3)~compute and record the potential congestion of the supergate $g_{c_n}$ by adding the RUDY induced by nets of $g_{c_n}$ to the RUDY map as in Definition~\ref{def5}, 
(\romannumeral4)~restore the original RUDY map.
\begin{owndefinition} 
    \label{def5}
    {\bf Potential congestion}: Let $K$ be the set of nets driving the gate $g_{c_n}$, 
    $l$ be the number of members of $K$,
    and $T_k$ be the set of tiles that intersect the bounding box of net $k$, where $k \in K$. The potential congestion of net $k$ is defined as:
    \begin{small}
        \begin{equation}
        \label{eq:congestion}
            \begin{aligned}
                \mathrm{Cong}(k) &= \max_{t \in T_k} \mathrm{RUDY}(t) + \sum_{t \in T_k} \frac{\mathrm{RUDY}(t)}{num_{T_k}}, \\
                PC(g_{c_n}) &= \sum_{k \in K} \mathrm{Cong}(k) \times \left(w^k + h^k\right) + PC(g_{c_{n,k}}) / \text{ERef},
            \end{aligned}
        \end{equation}
    \end{small}%
    where $num_{T_k}$ is the number of tiles in $T_k$, $PC(g_{c_{n,k}})$ is the potential congestion introduced by the best supergate matched for node $c_{n,k}$ in the previous iteration.
\end{owndefinition}

\begin{table*}[t]
  \centering
  \fontsize{8}{7.5}\selectfont
  \caption{The experimental results on the EPFL benchmark~\cite{23_epfl} with ASAP 7nm technology.}
  \label{tab:exp3}\setlength\tabcolsep{0.5pt}
  \begin{tabularx}{\hsize}{@{}@{\extracolsep{\fill}}lrrrrrrrrrrrrrrr@{}}
  \toprule
  \multirow{3}[0]{*}{Benchmark} & \multicolumn{3}{c}{Baseline~\cite{19PGMACTC_Ajayi_openroad}}  & \multicolumn{3}{c}{OpenPhySyn~\cite{20WOSET_Agiza_openphysyn}} & \multicolumn{3}{c}{\texttt{PigMap}-Performance~\cite{24ICCAD_Pan_Physically}} & \multicolumn{3}{c}{\texttt{PigMap}-Power~\cite{24ICCAD_Pan_Physically}} & \multicolumn{3}{c}{\texttt{PigMap2}} \\
  \cmidrule(lr){2-4} \cmidrule(lr){5-7} \cmidrule(lr){8-10} \cmidrule(lr){11-13} \cmidrule(lr){14-16}
  & Delay & Area  & Power & Delay & Area  & Power & Delay & Area  & Power  & Delay & Area  & Power & Delay & Area  & Power  \\
  & (ns) & ($\mu\text{m}^2$) & (mW) & (ns) & ($\mu\text{m}^2$) & (mW) & (ns) & ($\mu\text{m}^2$) & (mW) & (ns) & ($\mu\text{m}^2$) & (mW) & (ns) & ($\mu\text{m}^2$) & (mW) \\
  \midrule
  Adder & 6.069 & 78.66 & 0.02 & 4.834 & 87.48 & 0.02 & 4.883 & 83.33 & 0.02 & 6.102 & 78.80 & 0.02 & 5.108 & 89.77 & 0.02 \\
  Arbiter & 1.134 & 911.24 & 1.32 & 1.109 & 909.08 & 1.32 & 1.066 & 796.00 & 0.95 & 1.101 & 804.13 & 0.93 & 1.060 & 920.68 & 1.33 \\
  Bar & 1.009 & 266.44 & 0.84 & 0.814 & 265.36 & 0.84 & 0.791 & 275.70 & 0.90 & 0.599 & 268.99 & 0.80 & 0.660 & 312.74 & 0.72 \\
  Cavlc & 0.310 & 40.81 & 0.12 & 0.311 & 41.14 & 0.13 & 0.304 & 42.34 & 0.13 & 0.304 & 42.34 & 0.13 & 0.309 & 44.45 & 0.135 \\
  Ctrl & 0.165 & 13.38 & 0.10 & 0.160 & 12.54 & 0.08 & 0.145 & 11.84 & 0.07 & 0.159 & 12.64 & 0.08 & 0.148 & 13.84 & 0.10 \\
  Dec & 0.184 & 53.13 & 0.10 & 0.184 & 53.74 & 0.10 & 0.187 & 60.70 & 0.14 & 0.218 & 60.01 & 0.10 & 0.194 & 49.95 & 0.08 \\
  Div & 61.327 & 5,514.20 & 1.54 & \multicolumn{3}{c}{N/A} & 45.059 & 5,813.00 & 1.80 & 64.989 & 5,150.50 & 1.26 & 62.355 & 4,213.27 & 1.42 \\
  Hyp & 362.078 & 13,431.56 & 13.14 & \multicolumn{3}{c}{N/A} & 357.517 & 17,103.80 & 15.38 & 363.869 & 16,640.60 & 10.40 & 395.029 & 16,510.80 & 1.69 \\
  I2c & 0.259 & 110.33 & 0.48 & 0.254 & 108.68 & 0.46 & 0.245 & 111.00 & 0.48 & 0.245 & 111.00 & 0.48 & 0.269 & 121.95 & 0.54 \\
  Int2float & 0.186 & 16.53 & 0.20 & 0.191 & 16.87 & 0.20 & 0.172 & 17.35 & 0.20 & 0.188 & 17.74 & 0.19 & 0.206 & 17.51 & 0.10 \\
  Log2 & 12.417 & 1,516.47 & 0.65 & 10.958 & 1,509.50 & 1.00 & 7.202 & 1,854.44 & 0.71 & 10.521 & 1,642.15 & 0.68 & 8.338 & 1,912.90 & 0.37 \\
  Max & 3.558 & 225.01 & 0.19 & 3.351 & 225.23 & 0.18 & 3.381 & 233.75 & 0.21 & 3.463 & 215.26 & 0.17 & 3.705 & 241.02 & 0.20 \\
  Mem\_ctrl & 2.528 & 2,997.41 & 1.64 & 2.535 & 3,000.87 & 1.64 & 2.502 & 3,244.81 & 1.75 & 2.608 & 3,158.92 & 1.54 & 2.487 & 3,376.29 & 2.07 \\
  multiplier & 6.400 & 1,187.95 & 1.46 & \multicolumn{3}{c}{N/A} & 4.619 & 1,511.97 & 1.61 & 6.053 & 1,389.86 & 1.42 & 4.855 & 1,513.29 & 2.00 \\
  Priority & 2.540 & 75.15 & 0.03 & 2.526 & 76.12 & 0.03 & 2.227 & 87.03 & 0.04 & 2.832 & 81.22 & 0.02 & 2.703 & 79.11 & 0.04 \\
  Router & 0.583 & 23.01 & 0.03 & 0.586 & 22.92 & 0.03 & 0.611 & 22.73 & 0.03 & 0.628 & 21.93 & 0.03 & 0.654 & 26.01 & 0.04 \\
  Sin & 4.328 & 317.38 & 0.13 & \multicolumn{3}{c}{N/A} & 3.743 & 356.62 & 0.17 & 4.418 & 336.51 & 0.12 & 3.551 & 383.31 & 0.12 \\
  Sqrt & 105.363 & 2,170.41 & 3.24 & 98.392 & 2,184.75 & 4.24 & 89.621 & 1,940.95 & 3.16 & 101.400 & 1,600.52 & 2.88 & 75.364 & 1,726.16 & 3.63 \\
  Square & 6.703 & 1,016.36 & 0.75 & 6.658 & 1,017.22 & 0.75 & 4.620 & 1,419.43 & 0.82 & 5.899 & 1,243.71 & 0.74 & 6.029 & 1,293.39 & 0.849 \\
  voter & 1.644 & 978.60 & 2.07 & 1.610 & 974.02 & 2.09 & 1.341 & 1,089.46 & 2.13 & 1.625 & 988.98 & 1.90 & 1.324 & 1,230.33 & 1.35 \\
  \midrule
  {\bf Geo.} & 2.682 & 317.41 & 0.40 & 1.423 & 194.32 & 0.30 & 2.308 & 342.02 & 0.42 & 2.602 & 324.65 & 0.36 & 2.450 & 345.93 & 0.35 \\
  {\bf Impro.} & 1.00 & 1.00 & 1.00 & 0.95 & 1.00 & 1.03 & 0.86 & 1.08 & 1.06 & 0.97 & 1.02 & 0.91 & 0.91 & 1.09 & 0.88 \\
  {\bf Over.} & \multicolumn{3}{c}{1.000} & \multicolumn{3}{c}{\textbf{$0.986^*$}} & \multicolumn{3}{c}{\textbf{0.980}} & \multicolumn{3}{c}{\textbf{0.903}} & \multicolumn{3}{c}{\textbf{0.873}} \\
  \bottomrule
  \end{tabularx}
  \begin{tablenotes}
      \footnotesize
      \item[] {\bf *}: Data with this superscript derived only from successful processing (excluding N/A data).
      \item[] {\bf Geo.}: The geometric mean of the above results, {\bf Impro.}: Geometric mean improvement of corresponding metric (new/old).
      \item[] {\bf Over.}: Product of the improvement ratios of delay, area, and power.
  \end{tablenotes}
  \vspace{-3mm}
\end{table*}

\begin{table*}[t]
    \centering
    \fontsize{8}{7.5}\selectfont
    \caption{The experimental results on the IWLS'05 benchmark~\cite{05_IWLS} with ASAP 7nm technology.}
    \label{tab:IWLS05}\setlength\tabcolsep{0.5pt}
    \begin{tabularx}{\hsize}{@{}@{\extracolsep{\fill}}lccccclrrrrrrrrr@{}}
    \toprule
    \multicolumn{1}{c}{\multirow{3}[0]{*}{Benchmark}} & \multicolumn{5}{c}{Baseline~\cite{19PGMACTC_Ajayi_openroad}}          & \multicolumn{5}{c}{OpenPhySyn~\cite{20WOSET_Agiza_openphysyn}}        & \multicolumn{5}{c}{\texttt{PigMap2}} \\
    \cmidrule(lr){2-6} \cmidrule(lr){7-11} \cmidrule(lr){12-16} 
    & \multirow{2}[0]{*}{\#cell} & WNS   & TNS   & Area  & Power & \multicolumn{1}{c}{\multirow{2}[0]{*}{\#cell}} & \multicolumn{1}{c}{WNS} & \multicolumn{1}{c}{TNS} & \multicolumn{1}{c}{Area} & \multicolumn{1}{c}{Power} & \multicolumn{1}{c}{\multirow{2}[0]{*}{\#cell}} & \multicolumn{1}{c}{WNS} & \multicolumn{1}{c}{TNS} & \multicolumn{1}{c}{Area} & \multicolumn{1}{c}{Power} \\
    &       & (ps)  & (ns)  & ($\mu\text{m}^2$) & (mW)  &       & \multicolumn{1}{c}{(ps)} & \multicolumn{1}{c}{(ns)} & \multicolumn{1}{c}{($\mu\text{m}^2$)} & \multicolumn{1}{c}{(mW)} &       & \multicolumn{1}{c}{(ps)} & \multicolumn{1}{c}{(ns)} & \multicolumn{1}{c}{($\mu\text{m}^2$)} & \multicolumn{1}{c}{(mW)} \\
    \midrule
    ac97\_ctrl & \multicolumn{1}{r}{12,517} & \multicolumn{1}{r}{-147.6} & \multicolumn{1}{r}{-180.2} & \multicolumn{1}{r}{1,710.0} & \multicolumn{1}{r}{0.07} & \multicolumn{1}{r}{12,861} & -16.0  & -0.7  & 1,905.1  & 0.02  & 12,390  & -22.7  & -0.6  & 1,508.2  & 0.03  \\
    aes\_core & \multicolumn{1}{r}{14,266} & \multicolumn{1}{r}{-86.5} & \multicolumn{1}{r}{-8.1} & \multicolumn{1}{r}{1,522.9} & \multicolumn{1}{r}{0.12} & \multicolumn{1}{r}{13,939} & -117.5  & -6.5  & 2,225.8  & 0.22  & 14,423  & -103.1  & -5.6  & 1,611.4  & 0.11  \\
    des\_perf & \multicolumn{1}{r}{19,292} & \multicolumn{1}{r}{-38.4} & \multicolumn{1}{r}{-2.8} & \multicolumn{1}{r}{2,380.4} & \multicolumn{1}{r}{0.07} & \multicolumn{1}{r}{20,189} & -14.2  & -2.2  & 2,799.1  & 0.06  & 19,718  & -138.3  & -25.7  & 2,341.5  & 0.06  \\
    pci\_bridge & \multicolumn{1}{r}{20,409} & \multicolumn{1}{r}{-370.7} & \multicolumn{1}{r}{-746.2} & \multicolumn{1}{r}{2,558.4} & \multicolumn{1}{r}{0.10} & \multicolumn{1}{r}{20,483} & -311.1  & -47.9  & 2,905.0  & 0.02  & 21,751  & -251.1  & -33.1  & 2,582.7  & 0.02  \\
    systemcaes & \multicolumn{1}{r}{9,812} & \multicolumn{1}{r}{-277.4} & \multicolumn{1}{r}{-58.9} & \multicolumn{1}{r}{1,064.9} & \multicolumn{1}{r}{0.08} & \multicolumn{5}{c}{N/A}  & 10,188  & -87.4  & -5.0  & 1,032.0  & 0.04  \\
    usb\_funct & \multicolumn{1}{r}{14,006} & \multicolumn{1}{r}{-344.3} & \multicolumn{1}{r}{-21.1} & \multicolumn{1}{r}{1,697.4} & \multicolumn{1}{r}{0.04} & \multicolumn{1}{r}{13,833} & -438.9  & -49.2  & 1,810.0  & 0.04  & 14,655  & -359.7  & -25.0  & 1,768.8  & 0.04  \\
    ethernet & \multicolumn{1}{r}{70,853} & \multicolumn{1}{r}{-674.6} & \multicolumn{1}{r}{-4,959.7} & \multicolumn{1}{r}{9,214.0} & \multicolumn{1}{r}{1.55} & \multicolumn{1}{r}{76,024} & -693.1  & -4,967.1  & 9,620.1  & 1.52  & 64,790  & -644.1  & -4,108.6  & 8,614.6  & 1.58  \\
    vga\_lcd & \multicolumn{1}{r}{111,392} & \multicolumn{1}{r}{-569.5} & \multicolumn{1}{r}{-6,397.1} & \multicolumn{1}{r}{14,415.4} & \multicolumn{1}{r}{0.22} & \multicolumn{5}{c}{N/A} & 102,923  & -523.3  & -5,611.5  & 15,294.9  & 0.22  \\
    \midrule 
    \textbf{Geo.} & \multicolumn{1}{r}{22,924} & \multicolumn{1}{r}{-225.4} & \multicolumn{1}{r}{-136.5} & \multicolumn{1}{r}{2,802.7} & \multicolumn{1}{r}{0.13} & \multicolumn{1}{r}{20,669} & -116.7  & -22.1  & 2,904.5  & 0.08  & 22,926  & -174.5  & -41.2  & 2,776.8  & 0.08  \\
    \textbf{Impro.} & \multicolumn{5}{c}{1.00}              &       & $0.63^*$  & $0.27^*$  & $1.16^*$  & $0.67^*$  &       & \textbf{0.77}/1.40  & \textbf{0.30}/1.17  & \textbf{0.99/0.85}  & \textbf{0.66/0.96}  \\
    \bottomrule
    \end{tabularx}
    \begin{tablenotes}
      \footnotesize
      \item[] {\bf *}: Data with this superscript are derived only from the six benchmarks successfully processed by OpenPhySyn (excluding N/A entries).
      \item[] {\bf r1/r2}: r1 is the geometric-mean metric ratio compared with Baseline across all eight benchmarks, while r2 compares with OpenPhySyn over the same six commonly completed benchmarks.
  \end{tablenotes}
  \vspace{-4mm}
\end{table*}

After each iteration of mapping optimization, constraint-assisted pruning is applied to accelerate the selection of the best supergate match.
This pruning process eliminates candidate matches that fail to meet the required timing constraints or violate physical constraints. 
Subsequently, a detailed comparison of all relevant parameters is conducted to definitively determine the best-performing supergate for each node.  
The chosen supergate is then recorded for future reference.  
To finalize the mapping solution for the entire network after these iterative optimizations, an inverse topological sort is performed on the POs to determine the globally optimal mapping solution, thereby converting the logic network into gate-level netlist.
\section{Experimental Results}
\label{sec:exp}
\texttt{PigMap2} is implemented in approximately 3k lines of C++ and utilizes the Mockturtle logic synthesis library~\cite{24_EPFL_mockturtle} for cut enumeration.
We run all experiments on a Linux server with an Intel Xeon Gold 6226R 2.9GHz CPU and 128GB memory. 
For back-end implementation and evaluation, we use the ASAP 7nm technology~\cite{16MJ_Clark_asap7} and the OpenROAD toolchain~\cite{19PGMACTC_Ajayi_openroad}.
Our evaluation covers both combinational and sequential circuits using distinct design flows.
For combinational circuits from the EPFL benchmark suite~\cite{23_epfl}, we apply \texttt{PigMap2} to generate the final netlist.
For the real-world designs in the IWLS'05 benchmark suite~\cite{05_IWLS}, we integrate \texttt{PigMap2} into a flow using the open-source tool Yosys~\cite{16_Wolf_yosys}.
First, the design is optimized using the default Yosys synthesis script. 
Next, \texttt{PigMap2} is used to map the combinational logic, while sequential elements are mapped using the `\texttt{dfflibmap}' command in Yosys separately. 
Finally, the two resulting netlists are merged to produce the complete post-mapping design.
PPA metrics are collected from the final routed design using OpenROAD's default parameters, targeting a 50\% utilization rate. 
To ensure a fair timing comparison, we assign a tight clock period to each benchmark to bring the final slack for all methods near zero.
To guarantee correctness, all final netlists are formally verified. 
Combinational circuits are validated using the `\texttt{cec}' command in ABC~\cite{24_abc}, while sequential circuits are verified using the `\texttt{equiv\_induct}' command in Yosys.

The remaining sections of the experiment are organized as follows. 
Section~\ref{subsec:main_result} presents an end-to-end evaluation of the experimental results on both combinational and real-world benchmarks.
Section~\ref{subsec:correlation} investigates the correlation between our proposed metrics and post-route metrics to validate their effectiveness.
Section~\ref{subsec:rt} provides a detailed runtime breakdown to identify bottlenecks and demonstrate the scalability of \texttt{PigMap2}.
Section~\ref{subsec:ablation} presents two ablation studies.
The first evaluates the impact of different IR placement strategies. 
Two special placement strategies are tested to emphasize the importance of correct IR placement.
The second examines the effect of incorporating RUDY-based routability awareness into the mapping process.

\subsection{End-to-end Evaluation}
\label{subsec:main_result}
\subsubsection{Evaluation on Combinational Circuits}
\label{subsec:combinational circuits}
We perform end-to-end experiments on the EPFL combinational benchmark suite to evaluate the timing and power optimization capabilities of \texttt{PigMap2}. 
We compare four distinct front-end mapping methodologies. 
The netlist produced by each is processed through a common back-end flow for place-and-route, using the default OpenROAD flow scripts for final evaluation~\cite{24_openroad_script}.
The four front-end scenarios are defined as follows:
\begin{itemize}[leftmargin=*,itemsep=3pt, topsep=2pt]
    \item Baseline: A Yosys flow utilizing only its technology mapping stage. We omit prior logic optimization steps to isolate the performance of the mapping algorithm itself.
    \item OpenPhySyn: The conventional physical synthesis flow executed with OpenPhySyn~\cite{20WOSET_Agiza_openphysyn}, following its standard flow.
    \item \texttt{PigMap}: Previous physically aware mapper~\cite{24ICCAD_Pan_Physically}.
    \item \texttt{PigMap2}: Our new physically aware mapping flow.
\end{itemize}
The experimental results are shown in Table~\ref{tab:exp3}, providing a detailed comparison that includes the post-route delay (Delay), standard cell area (Area), and power consumption (Power) for each method.
Compared to the baseline, \texttt{PigMap2} achieves an 8.6\% improvement in Delay and a 12.3\% reduction in Power, while increasing the Area by 9.0\%.
Our framework also demonstrates superior robustness compared to OpenPhySyn, which failed to process 4 of the 20 benchmarks.
On the 16 circuits that both tools completed, \texttt{PigMap2} delivers 4.1\% better Delay and 7.2\% lower Power.
To comprehensively evaluate the advancement over our previous work, we introduce a comprehensive metric, {\bf Over.}, calculated by multiplying the improvement ratios of Delay, Area, and Power. 
\texttt{PigMap2} achieves a 10.9\% improvement over \texttt{PigMap}-Performance and a 3.3\% improvement over \texttt{PigMap}-Power. 
These results demonstrate that \texttt{PigMap2} more effectively leverages physical information, leading to greater improvements across key design metrics.

\subsubsection{Evaluation on Sequential Circuits}
\label{subsubsec:sequential circuit}
To demonstrate the practical applicability of our approach to real-world designs, we extend our evaluation to a suite of large sequential circuits. 
As detailed in Table~\ref{tab:IWLS05}, \texttt{PigMap2} delivers substantial post-route improvements over the baseline across all key metrics, including cell count (\#cell), worst negative slack~(WNS), total negative slack~(TNS), standard cell area~(Area), and power consumption~(Power).  
The timing improvements are noteworthy. 
Specifically, \texttt{PigMap2} achieves a 22.6\% improvement in WNS and a 69.8\% reduction in TNS.
The simultaneous improvement in both WNS and TNS indicates that our method performs global timing optimization, addressing numerous paths rather than just the single worst one.
These timing gains are achieved alongside a 34.4\% reduction in power without increasing the instance area, showcasing a well-balanced optimization of PPA. 
Compared with OpenPhySyn on the six commonly completed benchmarks, our framework reduces area by 15.2\% and power by 4.1\%, while exhibiting higher geometric-mean WNS and TNS (primarily influenced by the \texttt{des\_perf} outlier, whereas \texttt{PigMap2} achieves better WNS on four of the six common circuits). 
Furthermore, \texttt{PigMap2} demonstrates scalability compared to other tools like OpenPhySyn, which failed on circuits with more than 100,000 gates. 
This success is attributed to the integration of multiple physical metrics during synthesis, rather than focusing on a single objective. 
The outstanding performance on these complex sequential circuits confirms that \texttt{PigMap2} is an effective and scalable solution for modern design challenges.
  
\begin{figure*}[t]
      \centering  
      \includegraphics[width=1\linewidth]{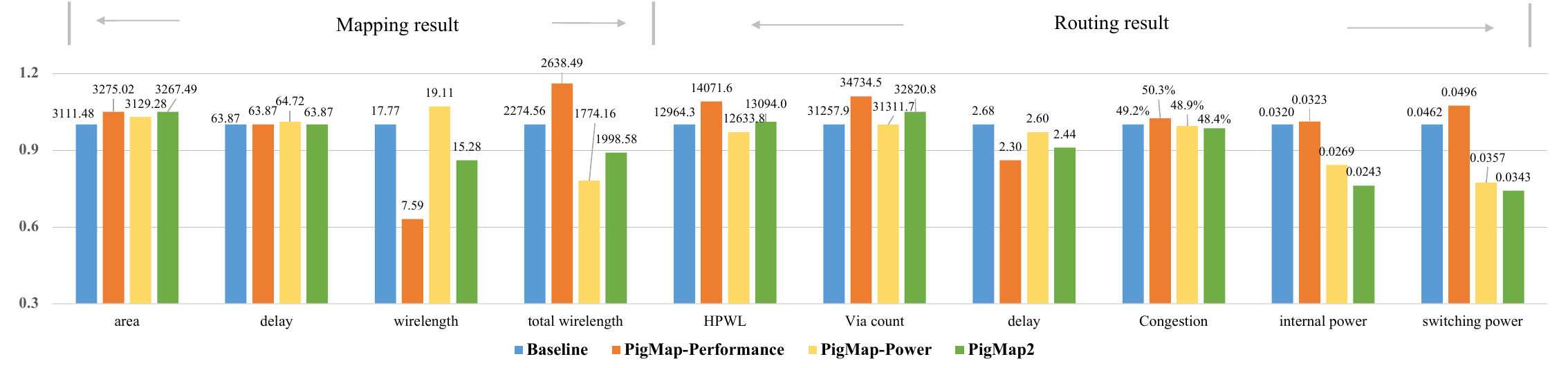}
      \caption{The mapping and routing results of \texttt{PigMap2}.}
      \label{fig:result}
      \vspace{-4mm}
\end{figure*}

\subsection{Metrics Analysis}
\label{subsec:correlation}
We compare the evolution of key metrics throughout the end-to-end flow for each method, highlighting the correlation between mapping-stage and post-route results.
The results are computed as the geometric mean across all EPFL benchmarks.
As shown in Figure~\ref{fig:result}, a critical distinction emerges during the mapping phase. 
The \texttt{PigMap}, for instance, optimizes wirelength selectively, focusing on performance or power modes, but not both. 
In contrast, \texttt{PigMap2} employs a more comprehensive approach, optimizing all relevant metrics simultaneously. 
This comprehensive strategy during mapping, which minimizes HPWL and routing congestion, translates into superior post-route outcomes, achieving comprehensive improvements in PPA.
In power analysis, we evaluated the combined internal and switching power consumption.
The significant power savings observed in \texttt{PigMap2} are a direct result of its wirelength reduction during the mapping stage. 
Shorter wires possess lower parasitic capacitance. 
This curtails switching power, a dominant component of a circuit's total power consumption, thereby leading to a more energy-efficient design.

\begin{figure}[t]
    \centering
    \includegraphics[width=0.8\linewidth]{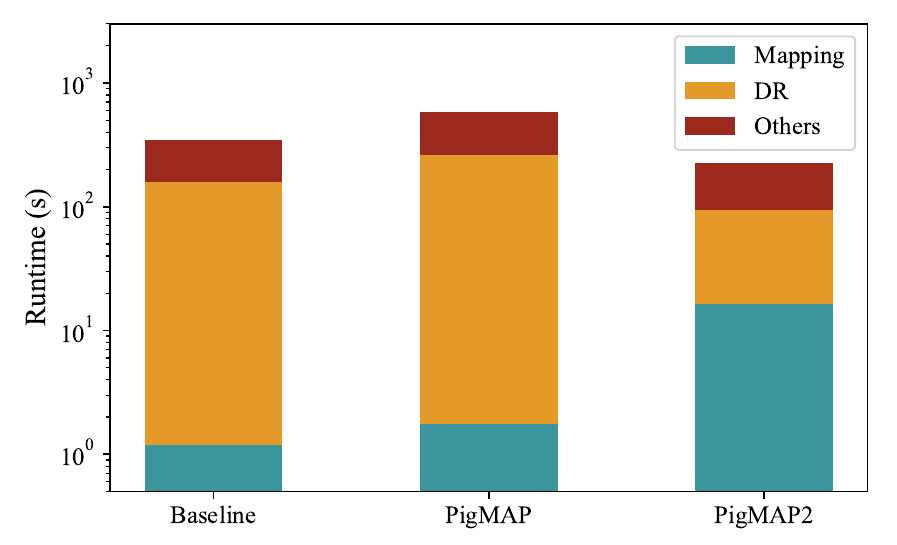}
    \caption{Runtime composition of different mapping strategies.}
    \label{fig:rt}
    \vspace{-3mm}
\end{figure}

\subsection{Runtime Analysis}
\label{subsec:rt}
Given the additional features in \texttt{PigMap2}, an increase in mapping runtime is anticipated. 
Our analysis, depicted in Figure~\ref{fig:rt}, breaks down the total runtime into technology mapping (green), detailed routing (yellow), and other stages (red), with mapping time shown on a logarithmic scale for clarity. 
The results reveal a key trade-off: \texttt{PigMap2}'s mapping runtime is higher than the baseline's, a direct consequence of its routability-aware computations.
However, this targeted investment in mapping time yields a substantial dividend in the back-end flow. 
Specifically, while mapping time increases by approximately 7$\times$, the routing time, the most time-consuming stage of the entire process, is reduced by over 50\%. 
This demonstrates that by mitigating routing issues early in the flow, \texttt{PigMap2} improves overall routability and accelerates final design closure.

\begin{figure}[t]
    \centering  
    \includegraphics[width=0.9\linewidth]{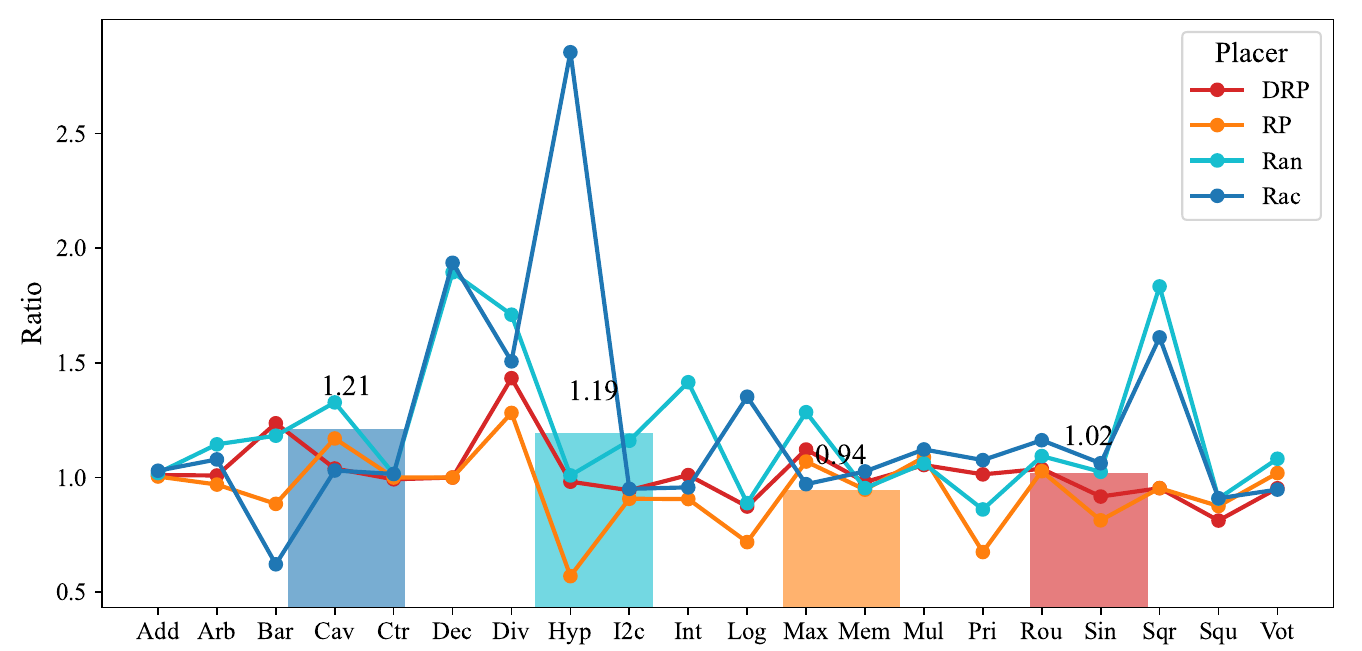}
    \caption{Overall PPA comparison over applying different IR placement strategies.}
    \label{fig:diffplacer}
    \vspace{-2mm}
\end{figure}

\subsection{Ablation Study}
\label{subsec:ablation}
\subsubsection{Impact of IR Placement}
\label{subsubsec:different placer}
In this section, we evaluate the importance of IR placement in our proposed flow and examine the effects of applying different IR placement strategies.
We compare our IR placer against two special placement strategies as well as two open-source placers, DREAMPlace~\cite{19DAC_Lin_Dreamplace} and RePlAce~\cite{19TCAD_Cheng_RePlAce}, to validate its effectiveness.
For each strategy, we extract IR positions from the corresponding placement and apply them to \texttt{PigMap2} for mapping.
The resulting netlists are then fed into the back-end flow for full place-and-route.
We use the product of post-route delay, area, and power as a metric to evaluate the overall circuit quality.
All results are normalized to those obtained using our IR placer.

The experimental results are presented in Figure~\ref{fig:diffplacer}.
The light blue curve (``Ran'') represents the average result from three independent random IR placements, where node locations are randomly assigned within the floorplan region.
These results are then used to run the complete back-end flow and to report the average PPA.
The dark blue curve, denoted as ``Rac'', corresponds to the results obtained from assigning all nodes to the center of the floorplan region.
Both ``Ran'' and ``Rac'' exhibit significant fluctuations, suggesting that poor IR placement leads to unstable outcomes.
In contrast, the red and orange curves generated by DREAMPlace and RePlAce produce more stable and competitive results.
As observed from the trends, the higher y-values of the blue curves indicate degraded overall performance.
This is clearly reflected in the bars of the same color.
The ``Rac'' and ``Ran'' strategies show a 21\% and 19\% degradation in the multiplied PPA metric compared to our method, while using the formal placer leads to comparable or even better results.
These experimental results underscore the importance of proper IR placement in the mapping process and demonstrate that our IR placer effectively incorporates physical information, thereby achieving consistent results comparable to a formal analytical placer.

\subsubsection{Impact of Routability Awareness}
\label{subsubsec:routability}
\begin{figure}[t]
  \centering  
  \includegraphics[width=0.9\linewidth]{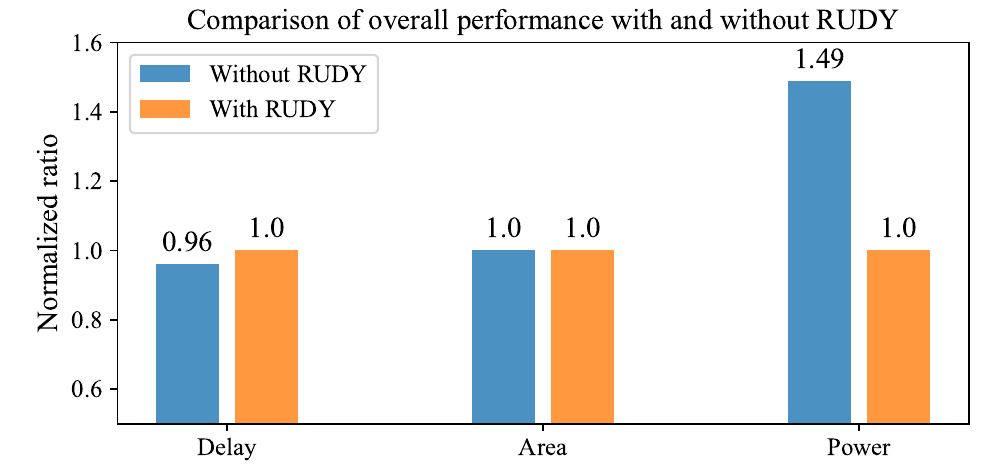}
  \caption{Comparison between with and without routability awareness.}
  \label{fig:rudyablation}
  \vspace{-2mm}
\end{figure}

Figure~\ref{fig:rudyablation} compares two scenarios:
(\romannumeral1)~the placement-aware scenario, in which results are obtained from a simplified version of our default flow that excludes RUDY-based routability awareness; and
(\romannumeral2)~the routability-aware scenario, in which results are generated using the full flow with RUDY enabled.
Both scenarios use the same set of hyperparameters.
Experiments were conducted on all benchmarks from the EPFL suite.
For both schemes, we compute the geometric mean of each metric across all benchmarks and normalize the results using the routability-aware configuration as the baseline.
The results indicate that incorporating routability awareness improves mapping effectiveness---yielding approximately 32.9\% lower power consumption at the cost of a 4\% increase in delay, with no significant change in area, demonstrating the trade-offs involved.

\section{Conclusion}
\label{sec:con}
The introduction of \texttt{PigMap2} in this paper addresses the challenges of incorporating physical awareness into the logic synthesis mapping process. 
By employing physically aware constraints to guide the mapping search, our framework enhances the correlation between logic synthesis and PD stages, achieving significant improvements in both performance and power consumption.
In \texttt{PigMap2}, we introduce routability awareness into the mapper, contributing to better overall performance and power consumption and faster convergence to the final design.
In addition, we extend the framework to support sequential circuits, enabling the generation of high-quality netlists for real-world designs.
Experiments show that our framework is not only suitable for the combinational circuits but also for real-world sequential circuits.
In the future, we plan to extend the \texttt{PigMap2} framework to consider gate sizing and gate cloning, which are the key challenges in further improving the performance of the synthesized netlist.
There is also potential to adapt \texttt{PigMap2} to process hierarchical designs, which is a common requirement in industry.

\ifCLASSOPTIONcaptionsoff
  \newpage
\fi

\scriptsize
\bibliographystyle{IEEEtran}
\bibliography{IEEEabrv,Bibliography}

\begin{thebibliography}{10}
\providecommand{\url}[1]{#1}
\csname url@rmstyle\endcsname
\providecommand{\newblock}{\relax}
\providecommand{\bibinfo}[2]{#2}
\providecommand\BIBentrySTDinterwordspacing{\spaceskip=0pt\relax}
\providecommand\BIBentryALTinterwordstretchfactor{4}
\providecommand\BIBentryALTinterwordspacing{\spaceskip=\fontdimen2\font plus
\BIBentryALTinterwordstretchfactor\fontdimen3\font minus
  \fontdimen4\font\relax}
\providecommand\BIBforeignlanguage[2]{{%
\expandafter\ifx\csname l@#1\endcsname\relax
\typeout{** WARNING: IEEEtran.bst: No hyphenation pattern has been}%
\typeout{** loaded for the language `#1'. Using the pattern for}%
\typeout{** the default language instead.}%
\else
\language=\csname l@#1\endcsname
\fi
#2}}

\bibitem{21IJCA_Bhardwaj_Shiftleft}
V.~Bhardwaj, ``Shift left trends for design convergence in soc: An eda
  perspective,'' \emph{International Journal of Computer Applications}, vol.
  174, no.~16, pp. 22--27, 2021.

\bibitem{07PI_Alpert_physyntec}
C.~J. Alpert, S.~K. Karandikar, Z.~Li, G.-J. Nam, S.~T. Quay, H.~Ren, C.~N.
  Sze, P.~G. Villarrubia, and M.~C. Yildiz, ``Techniques for fast physical
  synthesis,'' \emph{Proceedings of the IEEE}, vol.~95, no.~3, pp. 573--599,
  2007.

\bibitem{24DAC_Pu_Lesyn}
Y.~Pu, F.~Liu, Y.~Zhang, Z.~He, Y.~Lin, K.-Y. Chao, and B.~Yu, ``Lesyn:
  Placement-aware logic resynthesis for non-integer multiple-cell-height
  designs,'' in \emph{Proceedings of the 61st ACM/IEEE Design Automation
  Conference}, 2024, pp. 1--6.

\bibitem{20WOSET_Agiza_openphysyn}
A.~Agiza and S.~Reda, ``{OpenPhySyn}: An open-source physical synthesis
  optimization toolkit,'' in \emph{Workshop on Open-Source EDA Technology
  (WOSET)}, 2020.

\bibitem{94ICCAD_Togawa_maple}
N.~Togawa, M.~Sato, and T.~Ohtsuki, ``Maple: A simultaneous technology mapping,
  placement, and global routing algorithm for field-programmable gate arrays,''
  in \emph{IEEE/ACM International Conference on Computer-Aided Design}, 1994,
  pp. 156--163.

\bibitem{98TCAD_togawa_maple}
N.~Togawa, M.~Yanagisawa, and T.~Ohtsuki, ``Maple-opt: a performance-oriented
  simultaneous technology mapping, placement, and global routing algorithm for
  fpgas,'' \emph{IEEE TCAD}, vol.~17, no.~9, pp. 803--818, 1998.

\bibitem{08ICCAD_liu_delay}
Y.~Liu, R.~S. Shelar, and J.~Hu, ``Delay-optimal simultaneous technology
  mapping and placement with applications to timing optimization,'' in
  \emph{Proc.~ICCAD}.\hskip 1em plus 0.5em minus 0.4em\relax IEEE, 2008, pp.
  101--106.

\bibitem{97ICCAD_lou_exact}
J.~Lou \emph{et~al.}, ``An exact solution to simultaneous technology mapping
  and linear placement problem,'' in \emph{Proc.~ICCAD}.\hskip 1em plus 0.5em
  minus 0.4em\relax IEEE, 1997, pp. 671--675.

\bibitem{98DAC_salek_dsm}
A.~H. Salek, J.~Lou, and M.~Pedram, ``A dsm design flow: Putting floorplanning,
  technology-mapping, and gate-placement together,'' in \emph{Proc.~DAC}, 1998,
  pp. 128--134.

\bibitem{19VLSISOC_kirby_congestionnet}
R.~Kirby, S.~Godil, R.~Roy, and B.~Catanzaro, ``Congestionnet: Routing
  congestion prediction using deep graph neural networks,'' in
  \emph{Proc.~VLSI-SoC}.\hskip 1em plus 0.5em minus 0.4em\relax IEEE, 2019, pp.
  217--222.

\bibitem{22TCAD_xie_preplacenetlength}
Z.~Xie, R.~Liang, X.~Xu, J.~Hu, C.-C. Chang, J.~Pan, and Y.~Chen,
  ``Preplacement net length and timing estimation by customized graph neural
  network,'' \emph{IEEE TCAD}, vol.~41, no.~11, pp. 4667--4680, 2022.

\bibitem{23ICCAD_agiza_graphsym}
A.~Agiza, R.~Roy, T.~D. Ene, S.~Godil, S.~Reda, and B.~Catanzaro, ``Graphsym:
  Graph physical synthesis model,'' in \emph{Proc.~ICCAD}, 2023.

\bibitem{24ICCAD_Pan_Physically}
H.~Pan, C.~Lan, Y.~Liu, Z.~Wang, L.~Shang, X.~Zeng, F.~Yang, and K.~Zhu,
  ``Physically aware synthesis revisited: guiding technology mapping with
  primitive logic gate placement,'' in \emph{Proc.~ICCAD}, 2024.

\bibitem{06DAC_Mishchenko_DAG}
A.~Mishchenko, S.~Chatterjee, and R.~Brayton, ``Dag-aware aig rewriting a fresh
  look at combinational logic synthesis,'' in \emph{Proceedings of the 43rd
  annual Design Automation Conference}, 2006, pp. 532--535.

\bibitem{03TCAD_Pandini_Global}
D.~Pandini, L.~T. Pileggi, and A.~J. Strojwas, ``Global and local congestion
  optimization in technology mapping,'' \emph{IEEE Transactions on
  Computer-Aided Design of Integrated Circuits and Systems}, vol.~22, no.~4,
  pp. 498--505, 2003.

\bibitem{04ICCAD_Chatterjee_A}
S.~Chatterjee and R.~Brayton, ``A new incremental placement algorithm and its
  application to congestion-aware divisor extraction,'' in \emph{IEEE/ACM
  International Conference on Computer Aided Design, 2004. ICCAD-2004.}\hskip
  1em plus 0.5em minus 0.4em\relax IEEE, 2004, pp. 541--548.

\bibitem{07_Saxena_Congestion}
P.~Saxena, R.~S. Shelar, and S.~S. Sapatnekar, ``Congestion optimization during
  technology mapping and logic synthesis,'' \emph{Routing Congestion in VLSI
  Circuits: Estimation and Optimization}, pp. 189--229, 2007.

\bibitem{94TCAD_Schlag_Routability}
M.~Schlag, J.~Kong, and P.~K. Chan, ``Routability-driven technology mapping for
  lookup table-based fpga's,'' \emph{IEEE Transactions on Computer-Aided Design
  of Integrated Circuits and Systems}, vol.~13, no.~1, pp. 13--26, 1994.

\bibitem{05ISPD_Shelar_An}
R.~S. Shelar, P.~Saxena, X.~Wang, and S.~S. Sapatnekar, ``An efficient
  technology mapping algorithm targeting routing congestion under delay
  constraints,'' in \emph{Proceedings of the 2005 international symposium on
  Physical design}, 2005, pp. 137--144.

\bibitem{06TCAD_Shelar_Technology}
R.~Shelar, P.~Saxena, and S.~Sapatnekar, ``Technology mapping algorithm
  targeting routing congestion under delay constraints,'' \emph{IEEE
  Transactions on Computer-Aided Design of Integrated Circuits and Systems},
  vol.~25, no.~4, pp. 625--636, 2006.

\bibitem{07TCAD_karandikar_technology}
S.~K. Karandikar and S.~S. Sapatnekar, ``Technology mapping using logical
  effort for solving the load-distribution problem,'' \emph{IEEE TCAD},
  vol.~27, no.~1, pp. 45--58, 2007.

\bibitem{01ICCAD_Kutzschebauch_Congestion}
T.~Kutzschebauch and L.~Stok, ``Congestion aware layout driven logic
  synthesis,'' in \emph{IEEE/ACM International Conference on Computer Aided
  Design. ICCAD 2001. IEEE/ACM Digest of Technical Papers (Cat. No.
  01CH37281)}.\hskip 1em plus 0.5em minus 0.4em\relax IEEE, 2001, pp. 216--223.

\bibitem{02DATE_Pandini_Congestion}
D.~Pandini, L.~T. Pileggi, and A.~J. Strojwas, ``Congestion-aware logic
  synthesis,'' in \emph{Proceedings 2002 Design, Automation and Test in Europe
  Conference and Exhibition}.\hskip 1em plus 0.5em minus 0.4em\relax IEEE,
  2002, pp. 664--671.

\bibitem{02ISPD_Pandini_Understanding}
------, ``Understanding and addressing the impact of wiring congestion during
  technology mapping,'' in \emph{Proceedings of the 2002 international
  symposium on Physical design}, 2002, pp. 131--136.

\bibitem{12DAC_Li_guidingPDclosure}
Z.~Li, C.~J. Alpert, G.-J. Nam, C.~Sze, N.~Viswanathan, and N.~Y. Zhou,
  ``Guiding a physical design closure system to produce easier-to-route designs
  with more predictable timing,'' in \emph{Proc.~DAC}, 2012.

\bibitem{23ICCD_zhu_delay}
L.~Zhu and X.~Guo, ``Delay-driven physically-aware logic synthesis with
  informed search,'' in \emph{Proc.~ICCD}, 2023.

\bibitem{18ALS_Reis_Physical}
A.~I. Reis and J.~M. Matos, ``Physical awareness starting at
  technology-independent logic synthesis,'' \emph{Advanced Logic Synthesis},
  pp. 69--101, 2018.

\bibitem{01ICCAD_gosti_addressing}
W.~Gosti, S.~Khatri, and A.~L. Sangiovanni-Vincentelli, ``Addressing the timing
  closure problem by integrating logic optimization and placement,'' in
  \emph{Proc.~ICCAD}.\hskip 1em plus 0.5em minus 0.4em\relax IEEE, 2001, pp.
  224--231.

\bibitem{06DAC_Lin_Optimal}
J.~Y. Lin, D.~Chen, and J.~Cong, ``Optimal simultaneous mapping and clustering
  for fpga delay optimization,'' in \emph{Proceedings of the 43rd annual Design
  Automation Conference}, 2006, pp. 472--477.

\bibitem{11TCAD_Liu_Simultaneous}
Y.~Liu, R.~S. Shelar, and J.~Hu, ``Simultaneous technology mapping and
  placement for delay minimization,'' \emph{IEEE TCAD}, vol.~30, no.~3, pp.
  416--426, 2011.

\bibitem{13ICCAD_Ebrahimi_Aging}
M.~Ebrahimi, F.~Oboril, S.~Kiamehr, and M.~B. Tahoori, ``Aging-aware logic
  synthesis,'' in \emph{2013 IEEE/ACM International Conference on
  Computer-Aided Design (ICCAD)}.\hskip 1em plus 0.5em minus 0.4em\relax IEEE,
  2013, pp. 61--68.

\bibitem{93ASICON_gao_placement}
T.~Gao, K.-C. Chen, J.~Cong, Y.~Ding, and C.~Liu, ``Placement and placement
  driven technology mapping for fpga synthesis,'' in \emph{Proc.~ASICON}.\hskip
  1em plus 0.5em minus 0.4em\relax IEEE, 1993, pp. 91--94.

\bibitem{95TCAD_chen_combining}
C.-S. Chen, Y.-W. Tsay, T.~Hwang, A.~C.-H. Wu, and Y.-L. Lin, ``Combining
  technology mapping and placement for delay-minimization in fpga designs,''
  \emph{IEEE TCAD}, vol.~14, no.~9, pp. 1076--1084, 1995.

\bibitem{98ICCD_lu_combining}
A.~Lu, H.~Eisenmann, G.~Stenz, and F.~M. Johannes, ``Combining technology
  mapping with post-placement resynthesis for performance optimization,'' in
  \emph{Proc.~ICCD}.\hskip 1em plus 0.5em minus 0.4em\relax IEEE, 1998, pp.
  616--621.

\bibitem{98FPGA_pan_new}
P.~Pan and C.-C. Lin, ``A new retiming-based technology mapping algorithm for
  lut-based fpgas,'' in \emph{Proc.~FPGA}, 1998.

\bibitem{08ICCD_Huang_A}
S.-C. Huang and J.-H.~R. Jiang, ``A dynamic accuracy-refinement approach to
  timing-driven technology mapping,'' in \emph{2008 IEEE International
  Conference on Computer Design}.\hskip 1em plus 0.5em minus 0.4em\relax IEEE,
  2008, pp. 538--543.

\bibitem{09ISPD_Liu_A}
Y.~Liu and J.~Hu, ``A new algorithm for simultaneous gate sizing and threshold
  voltage assignment,'' in \emph{Proceedings of the 2009 international
  symposium on Physical design}, 2009, pp. 27--34.

\bibitem{24_openroad_script}
``Openroad-flow-scripts,'' 2024.

\bibitem{16MJ_Clark_asap7}
L.~T. Clark, V.~Vashishtha, L.~Shifren, A.~Gujja, S.~Sinha, B.~Cline,
  C.~Ramamurthy, and G.~Yeric, ``Asap7: A 7-nm finfet predictive process design
  kit,'' \emph{Microelectronics Journal}, vol.~53, pp. 105--115, 2016.

\bibitem{06IWLS_Alan_ScalableLS}
A.~Mishchenko and R.~Brayton, ``Scalable logic synthesis using a simple circuit
  structure,'' in \emph{Proc.~IWLS}, vol.~6, 2006, pp. 15--22.

\bibitem{97TODAES_benini_survey}
L.~Benini and G.~De~Micheli, ``A survey of boolean matching techniques for
  library binding,'' \emph{ACM TODAES}, vol.~2, no.~3, pp. 193--226, 1997.

\bibitem{04ICCAD_chen_daomap}
D.~Chen and J.~Cong, ``Daomap: a depth-optimal area optimization mapping
  algorithm for fpga designs,'' in \emph{IEEE/ACM International Conference on
  Computer Aided Design, 2004. ICCAD-2004.}\hskip 1em plus 0.5em minus
  0.4em\relax IEEE, 2004, pp. 752--759.

\bibitem{23ICCAD_calvino_technology}
A.~T. Calvino and G.~De~Micheli, ``Technology mapping using multi-output
  library cells,'' in \emph{Proc.~ICCAD}.\hskip 1em plus 0.5em minus
  0.4em\relax IEEE, 2023, pp. 1--9.

\bibitem{06TCAD_manohararajah_heuristics}
V.~Manohararajah, S.~D. Brown, and Z.~G. Vranesic, ``Heuristics for area
  minimization in lut-based fpga technology mapping,'' \emph{IEEE TCAD},
  vol.~25, no.~11, pp. 2331--2340, 2006.

\bibitem{19DAC_Lin_Dreamplace}
Y.~Lin, S.~Dhar, W.~Li, H.~Ren, B.~Khailany, and D.~Z. Pan, ``Dreamplace: Deep
  learning toolkit-enabled gpu acceleration for modern vlsi placement,'' in
  \emph{Proceedings of the 56th Annual Design Automation Conference 2019},
  2019, pp. 1--6.

\bibitem{22TODAES_Liu_graphplanner}
Y.~Liu, Z.~Ju, Z.~Li, M.~Dong, H.~Zhou, J.~Wang, F.~Yang, X.~Zeng, and
  L.~Shang, ``{GraphPlanner}: Floorplanning with graph neural network,''
  \emph{ACM TODAES}, vol.~28, no.~2, pp. 1--24, 2022.

\bibitem{19PGMACTC_Ajayi_openroad}
T.~Ajayi and D.~Blaauw, ``Openroad: Toward a self-driving, open-source digital
  layout implementation tool chain,'' in \emph{Proceedings of Government
  Microcircuit Applications and Critical Technology Conference}, 2019.

\bibitem{07DATE_Spindler_Fast}
P.~Spindler and F.~M. Johannes, ``Fast and accurate routing demand estimation
  for efficient routability-driven placement,'' in \emph{2007 Design,
  Automation \& Test in Europe Conference \& Exhibition}.\hskip 1em plus 0.5em
  minus 0.4em\relax IEEE, 2007, pp. 1--6.

\bibitem{05ISPD_Viswanathan_Fastplace}
N.~Viswanathan and C.~C.-N. Chu, ``Fastplace: efficient analytical placement
  using cell shifting, iterative local refinement and a hybrid net model,'' in
  \emph{Proceedings of the 2004 International Symposium on Physical
  Design}.\hskip 1em plus 0.5em minus 0.4em\relax ACM, 2004, pp. 26--33.

\bibitem{18ICCAD_xie_routenet}
Z.~Xie, Y.-H. Huang, G.-Q. Fang, H.~Ren, S.-Y. Fang, Y.~Chen, and J.~Hu,
  ``Routenet: Routability prediction for mixed-size designs using convolutional
  neural network,'' in \emph{2018 IEEE/ACM International Conference on
  Computer-Aided Design (ICCAD)}.\hskip 1em plus 0.5em minus 0.4em\relax IEEE,
  2018, pp. 1--8.

\bibitem{07ICCAD_alan_priorityMapping}
A.~Mishchenko, S.~Cho, S.~Chatterjee, and R.~Brayton, ``Combinational and
  sequential mapping with priority cuts,'' in \emph{Proc.~ICCAD}, 2007, pp.
  354--361.

\bibitem{23_epfl}
{EPFL}, ``{EPFL} combinational benchmark suite,''
  \url{https://github.com/lsils/benchmarks}, 2024.

\bibitem{05_IWLS}
{Christoph Albrecht}, ``{IWLS 2005 benchmarks},''
  \url{https://iwls.org/iwls2005/benchmarks.html}, 2005.

\bibitem{24_EPFL_mockturtle}
{EPFL}, ``{Mockturtle},'' \url{https://github.com/lsils/mockturtle}, 2024.

\bibitem{16_Wolf_yosys}
C.~Wolf, ``Yosys open synthesis suite,'' 2016.

\bibitem{24_abc}
{Alan Mishchenko}, ``{ABC}: System for sequential logic synthesis and formal
  verification,'' \url{https://github.com/berkeley-abc/abc}, 2024.

\bibitem{19TCAD_Cheng_RePlAce}
C.-K. Cheng, A.~B. Kahng, I.~Kang, and L.~Wang, ``Replace: Advancing solution
  quality and routability validation in global placement,'' \emph{IEEE
  Transactions on Computer-Aided Design of Integrated Circuits and Systems},
  vol.~38, no.~9, pp. 1717--1730, 2019.

\end{thebibliography}

\vspace{-6mm}

\begin{minipage}[ht]{0.48\textwidth}
    \begin{IEEEbiography}[{\includegraphics[width=1in,height=1.25in,clip,keepaspectratio]{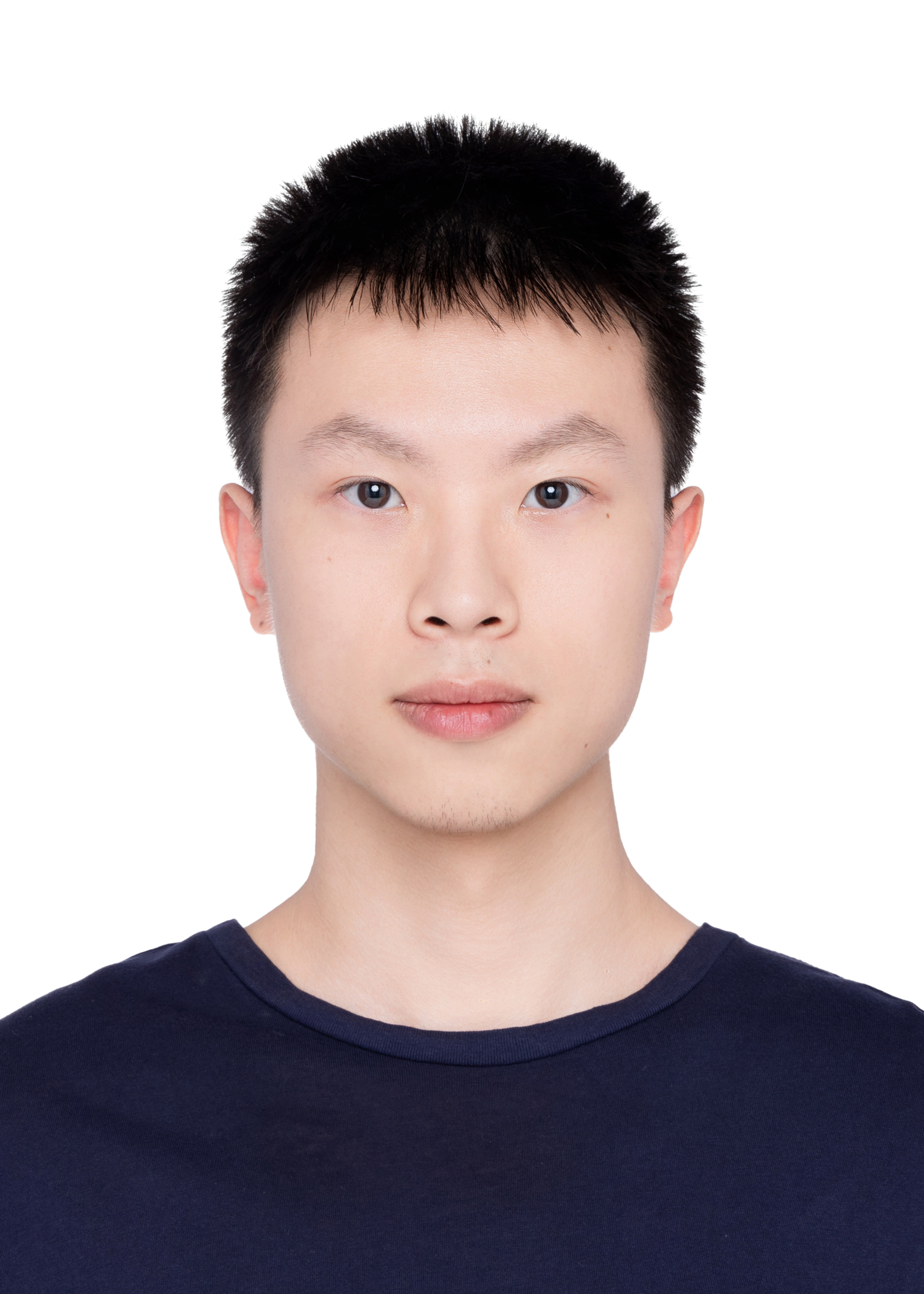}}]{Cunqing Lan}
        received the B.S. degree from Hebei University of Technology, Tianjin, China, in 2022. He is currently pursuing his M.S. degree in electronic science and technology at Fudan University, Shanghai, China. His current research interests include the physical awareness of logic synthesis and its applications.
    \end{IEEEbiography}
\end{minipage}
\hfill

\vspace{-6mm}

\begin{minipage}[ht]{0.48\textwidth}
    \begin{IEEEbiography}[{\includegraphics[width=1in,height=1.25in,clip,keepaspectratio]{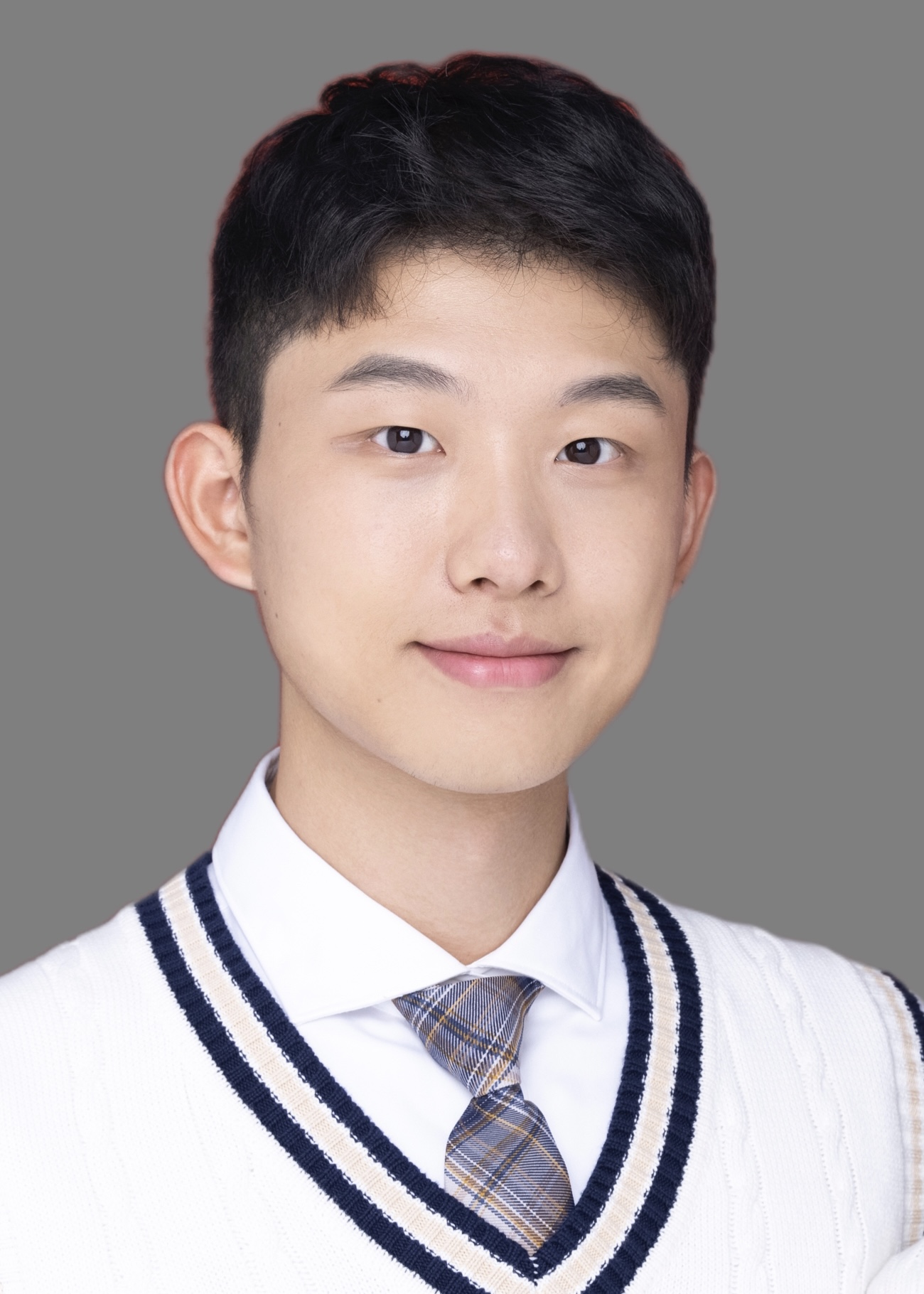}}]{Hongyang Pan}
        received the B.S. degree and M.S. degree from Ningbo University, in 2019 and 2023, respectively. Now he is pursuing his Ph.D. degree in electronic science and technology at Fudan University. He has won the Best Paper Award at CCFDAC'21, and Honorable Mention Paper at ISEDA'24. He is actively maintaining the logic synthesis framework phyLS (\url{https://github.com/panhomyoung/phyLS}). His current research interests include the many aspects of logic synthesis and its applications.
    \end{IEEEbiography}
\end{minipage}
\hfill

\vspace{-6mm}

\begin{minipage}[ht]{0.48\textwidth}
    \begin{IEEEbiography}[{\includegraphics[width=1in,height=1.25in,clip,keepaspectratio]{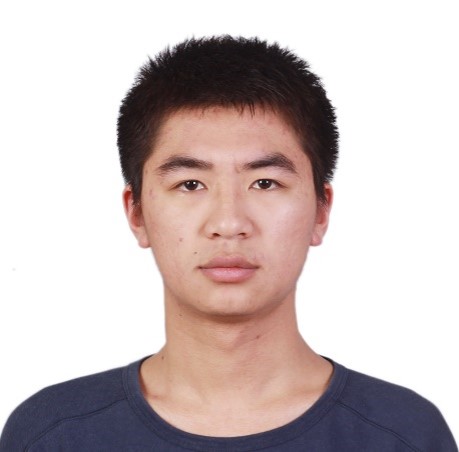}}]{Zhiang Wang} is currently an Assistant Professor with the College of Integrated Circuits and Nano-Micro Electronics, Fudan University.
    He received his Ph.D. degree in electrical and computer engineering from the University of California, San Diego in 2024. His current research interests include 
    physical design, GPU-accelerated EDA and machine learning for EDA.
    \end{IEEEbiography}
\end{minipage}
\hfill

\vspace{-6mm}
    
\begin{minipage}[ht]{0.48\textwidth}
    \begin{IEEEbiography}[{\includegraphics[height=1.25in,clip,keepaspectratio]{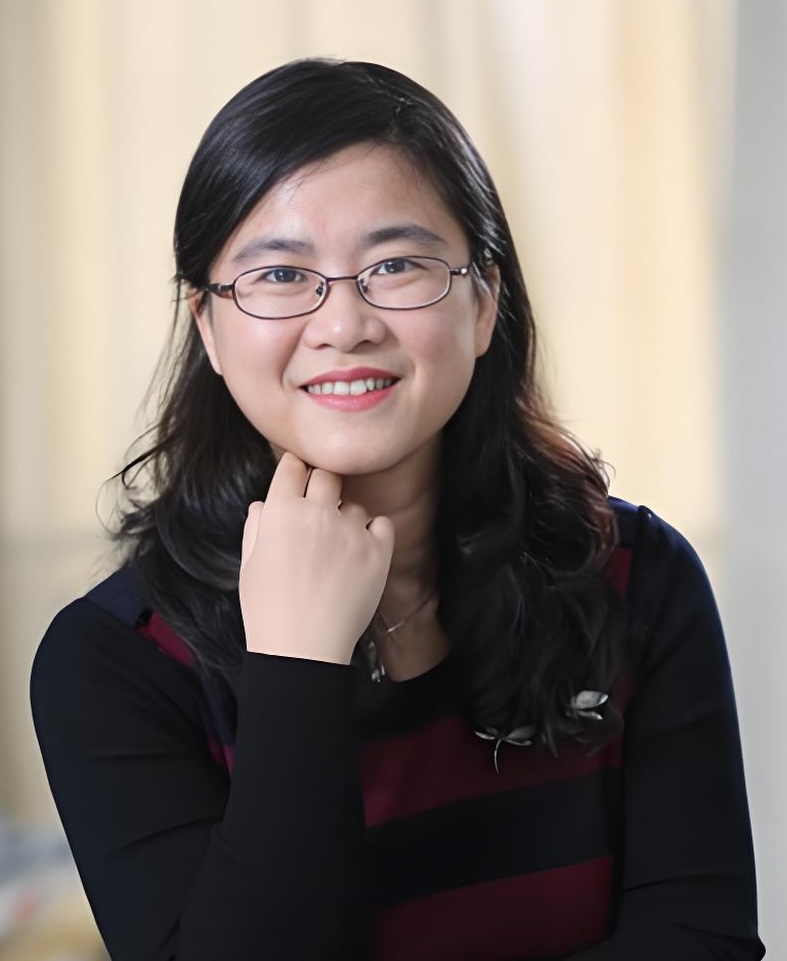}}]{Xuan Zeng} (Senior Member, {IEEE})
        received the B.S. and Ph.D. degrees in electrical engineering from Fudan University, Shanghai, China, in 1991 and 1997, respectively. She is currently a Full Professor with the School of Microelectronics, Fudan University, where she served as the Director of the State Key Laboratory of Application Specific Integrated Circuits (ASIC) and Systems from 2008 to 2012. She was a Visiting Professor with the Department of Electrical Engineering, Texas A\&M University, College Station, TX, USA, and the Microelectronics Department, Technische Universiteit Delft, Delft, The Netherlands, in 2002 and 2003, respectively. Her current research interests include analog circuit modeling and synthesis, design for manufacturability, high-speed interconnect analysis and optimization, and circuit simulation. Prof. Zeng received the Changjiang Distinguished Professor with the Ministry of Education Department of China in 2014, the Chinese National Science Funds for Distinguished Young Scientists in 2011, the First-Class of Natural Science Prize of Shanghai in 2012, the 10th For Women in Science Award in China in 2013, and the Shanghai Municipal Natural Science Peony Award in 2014. She received the Best Paper Award from the 8th IEEE Annual Ubiquitous Computing, Electronics and Mobile Communication Conference 2017. 
    \end{IEEEbiography}
\end{minipage}
\hfill

\vspace{-6mm}

\begin{minipage}[ht]{0.48\textwidth}
    \begin{IEEEbiography}[{\includegraphics[height=1.25in,clip,keepaspectratio]{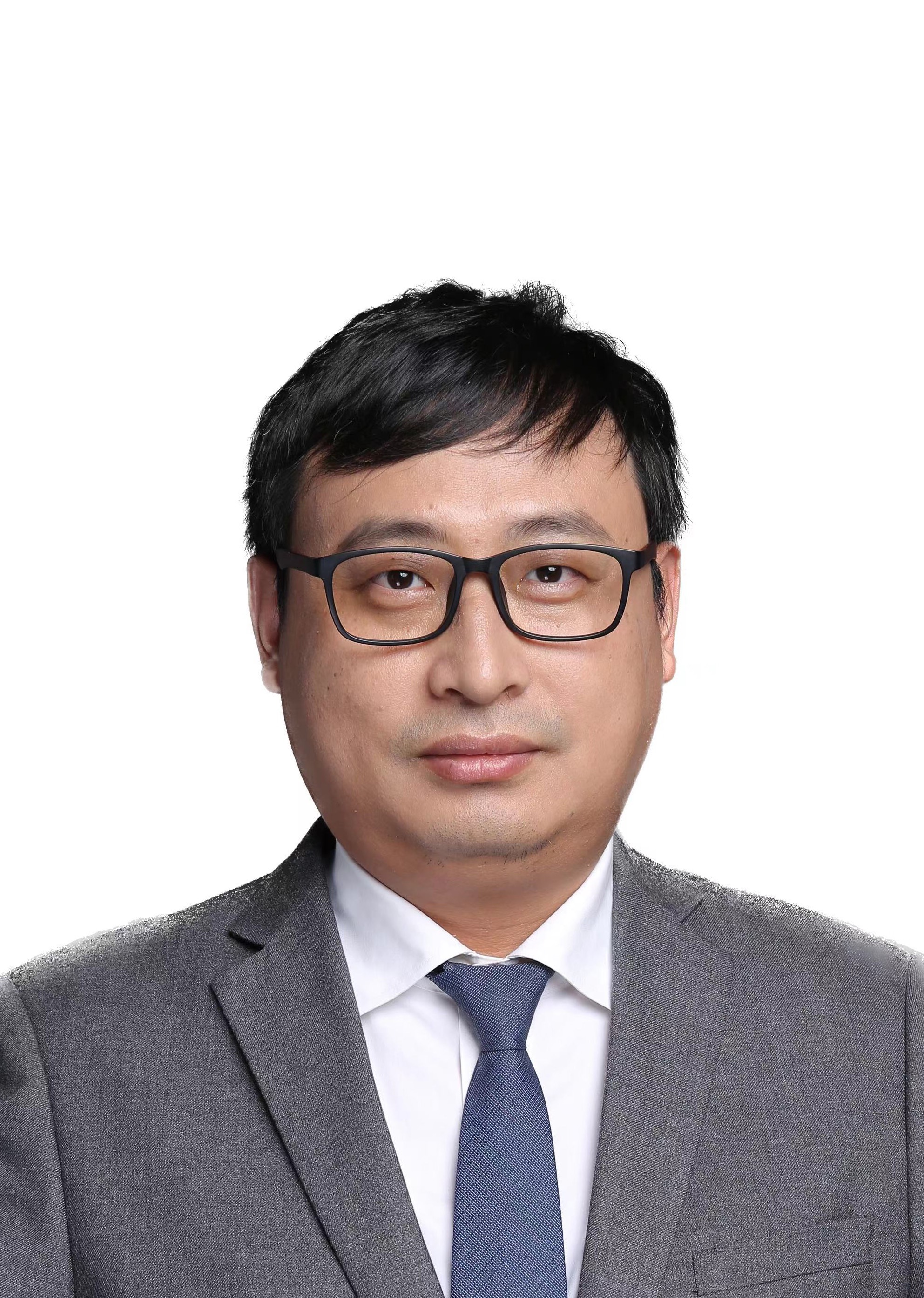}}]{Fan Yang} (Member, {IEEE}) 
        received the B.S. degree from Xi'an Jiaotong University, Xi'an, China, in 2003, and the Ph.D. degree from Fudan University, Shanghai, China, in 2008. He is currently a Full Professor with the School of Microelectronics, Fudan University. His research interests include model order reduction, circuit simulation, high-level synthesis, acceleration of artificial neural networks, and yield analysis and design for manufacturability.
    \end{IEEEbiography}
\end{minipage}
\hfill

\vspace{-6mm}

\begin{minipage}[ht]{0.48\textwidth}
    \begin{IEEEbiography}[{\includegraphics[height=1.25in,clip,keepaspectratio]{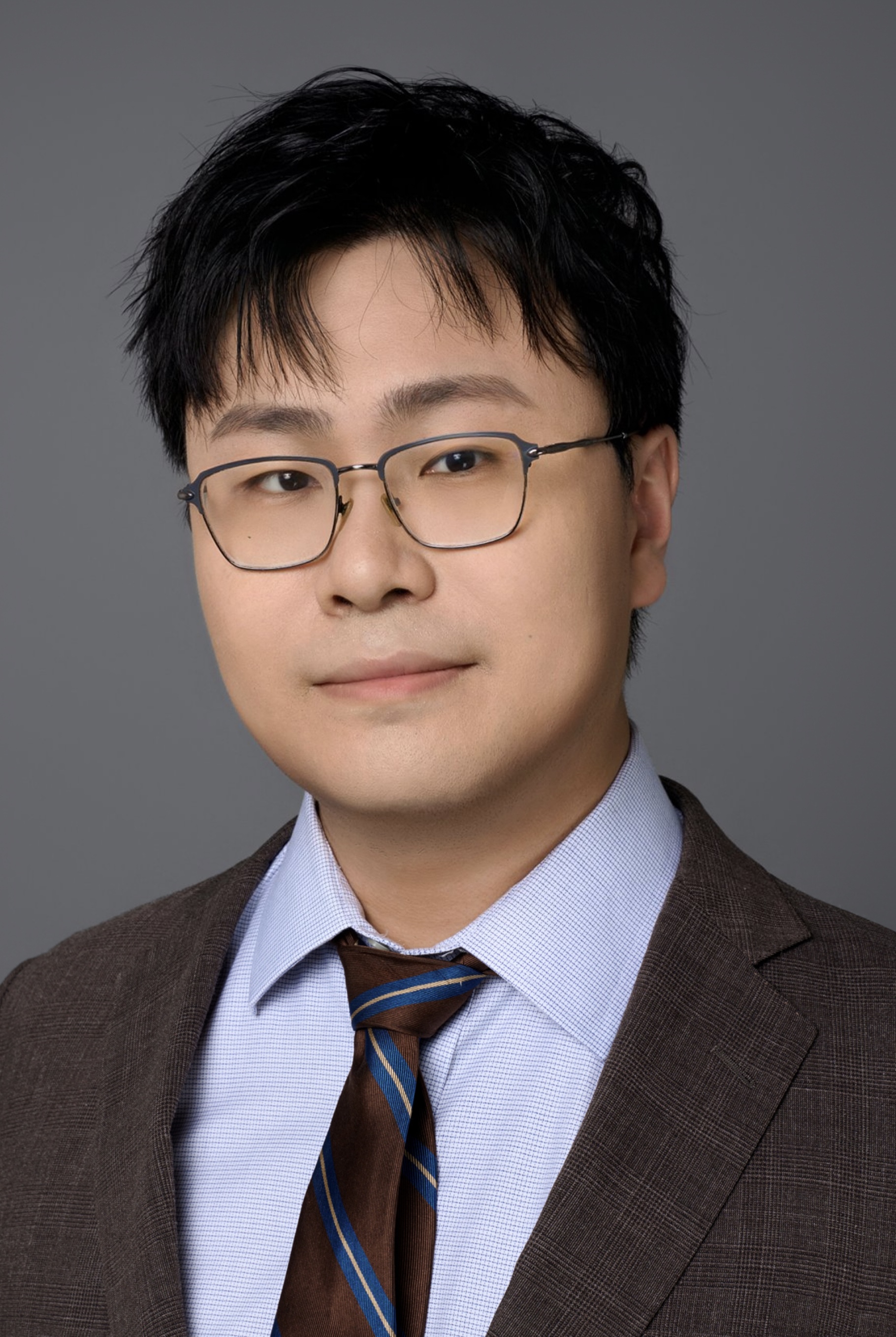}}]{Keren Zhu} (S'14-M'22)
        is currently an Associate Professor with the School of Microelectronics, Fudan University. He obtained his Ph.D. in Chandra Family Department of Electrical and Computer Engineering at The University of Texas at Austin in 2022. He received his B.S.~degree in Electrical Engineering with highest distinction from University of Wisconsin-Madison in 2016. 
       His current research interests include physical design automation, analog integrated circuit design automation, and logic synthesis.
    \end{IEEEbiography}
\end{minipage}

\vfill

\end{document}